\documentclass[12pt,a4paper]{article}  
\usepackage{amsmath}
\usepackage{amssymb}
\usepackage{epsfig}
\usepackage{epstopdf}
\usepackage{graphicx}
\usepackage{subfigure}
\usepackage{commath}
\usepackage{float}
\usepackage[left=2.0cm,right=2.0cm, top=2.5cm,bottom=2.5cm]{geometry}
\usepackage{cite}
\usepackage{times}  %for times font
\usepackage[colorlinks=true, linkcolor=blue, citecolor=red, urlcolor=blue]{hyperref} %for colored links

\begin{document} 
\newcommand{\sheptitle}
{Effects of variation of SUSY-breaking scale on radiative breaking of $\mu$-$\tau$ reflection symmetry in the minimal seesaw}
\newcommand{\shepauthor}
{ Prokash Pegu\footnote{ E-mail: peguprokash202@gmail.com} and Chandan Duarah \footnote{ E-mail: chandanduarah@dibru.ac.in}}
\newcommand{\shepaddress}
   { Department of Physics, Dibrugarh University,
               Dibrugarh - 786004, India }
\newcommand{\shepabstract} 
{We investigate the effects of variation in the SUSY-breaking scale on radiative deviations from $\mu$--$\tau$ reflection symmetry in the minimal seesaw framework. This study is primarily based on our previous work \cite{PD}. We impose exact $\mu$--$\tau$ reflection symmetry at the high-energy scale $\Lambda_{\mu\tau}=10^{14}~\mathrm{GeV}$ and study the radiatively corrected neutrino parameters at the electroweak scale, $\Lambda_{\rm EW}=172.76~\mathrm{GeV}$. The high-energy and low-energy parameters are connected through analytical expressions derived from the one-loop RGE of the effective Majorana neutrino mass matrix using the integral solution method. The RG evolution proceeds in two stages: it is governed by the MSSM above the SUSY-breaking scale $\Lambda_s$ and by the SM below it. We numerically investigate the amount of radiative deviations by considering three representative values of the SUSY-breaking scale, namely, $\Lambda_s=1\ TeV$, $7\ TeV$, and $14~\mathrm{TeV}$. The effects of varying $\Lambda_s$ are examined separately for three representative values of $\tan\beta=10$, $30$, and $50$. We find that increasing $\Lambda_s$ enhances radiative corrections and produces systematic shifts in the low-energy neutrino masses, mass-squared differences, mixing angles, and CP phases. For fixed high-energy inputs, the mass-squared differences show the strongest sensitivity to $\Lambda_s$, while the mixing angles and CP phases exhibit weaker sensitivity.\\

Key-words: Lepton mixing, $\mu-\tau$ reflection symmetry, minimal seesaw, radiative corrections, SUSY-breaking scale.
 }
%8888888888888888888888888888888888888888888888888888888888888888
\begin{titlepage}
\begin{flushright}
%hep-ph/yymmnnn
\end{flushright}
\begin{center}
{\large{\bf\sheptitle}}
\bigskip\\
\shepauthor
\\
\mbox{}\\
{\it\shepaddress}\\
\vspace{.5in}
{\bf Abstract }
\bigskip
\end{center}
\setcounter{page}{0}
\shepabstract
\end{titlepage}
%%%%%%%%%%%%

\section{Introduction}
\indent~ The discovery of neutrino oscillations in 1998~\cite{SK1} marked a significant milestone in neutrino physics, providing compelling evidence for nonzero neutrino masses and lepton flavor mixing. This phenomenon is described by the $3\times3$ unitary Pontecorvo--Maki--Nakagawa--Sakata (PMNS) mixing matrix, which is parametrized by three mixing angles, namely the solar mixing angle $\theta_{12}$, the atmospheric mixing angle $\theta_{23}$, and the reactor mixing angle $\theta_{13}$, together with one Dirac CP phase $\delta$ and two Majorana phases $\rho$ and $\sigma$. We write the lepton mixing matrix as
\begin{equation}
U=VP,
\label{eq:BC}
\end{equation}
where
\begin{equation}
V = \left(\begin{array}{ccc}
c_{12}c_{13}&s_{12}c_{13}&s_{13}{e}^{-i\delta}\\
-s_{12}c_{23}-c_{12}s_{23}s_{13}{e}^{i\delta}&c_{12}c_{23}-s_{12}s_{23}s_{13}{e}^{i\delta}&s_{23}c_{13}\\
s_{12}s_{23}-c_{12}c_{23}s_{13}{e}^{i\delta}&-c_{12}s_{23}-s_{12}c_{23}s_{13}{e}^{i\delta}&c_{23}c_{13}
\end{array}\right),\label{eq:AC}
\end{equation}
and 
\begin{equation}
P=\operatorname{Diag}
\left(e^{i\rho},e^{i\sigma},1\right).\label{eq:H}
\end{equation}
Here, $s_{ij}=\sin\theta_{ij}$ and $c_{ij}=\cos\theta_{ij}$, with $ij=12,23,13$.\\
\indent~ Significant progress has been achieved in determining the neutrino mixing parameters through solar, atmospheric, reactor, and accelerator neutrino oscillation experiments. The three mixing angles $\theta_{12}$, $\theta_{23}$, and $\theta_{13}$, the two independent mass-squared differences, $\Delta m^2_{21}=m^2_2-m^2_1$ and 
 $\vert{\Delta m^2_{31}}\vert=\vert{m^2_3-m^2_{1}}\vert/  \vert{\Delta m^2_{32}} \vert =\vert{m^2_3-m^2_{2}}\vert$
and the Dirac CP phase $\delta$ have been measured with considerable precision \cite{SK2,SNO1,MINOS1,DAYA1,Reno,Dchooz,T2K1,Nova2,ICE3,global2}. The latest global-fit results for these parameters are summarized in Table 1 \cite{global2}. Despite this progress, several important questions remain open, including the octant of $\theta_{23}$, the Majorana CP phases, the neutrino mass order and the absolute neutrino mass scale. Cosmological observations provide an upper bound on the sum of the neutrino masses, $\sum m_i<0.12~\mathrm{eV}$ ($i=1,2,3$) \cite{Mass1}. In addition, neutrinoless double-beta decay ($0\nu\beta\beta$) provides an important probe of the Majorana nature of neutrinos and their CP phases. The decay rate of this process is governed by the effective Majorana mass $|\langle m\rangle_{ee}|$, for which the KamLAND-Zen Collaboration currently provides one of the most stringent experimental upper limits \cite{Kam}.\\
\indent~ The atmospheric mixing angle $\theta_{23}$ is experimentally found to be close to its maximal value of $45^\circ$, while the Dirac CP phase is favored in the vicinity of $270^\circ$ for inverted neutrino mass ordering \cite{global2}. These observations have motivated extensive studies of flavor symmetries capable of explaining the observed pattern of lepton mixing. Among them, $\mu$--$\tau$ reflection symmetry is particularly appealing because, in its exact limit, it predicts
\begin{equation}
\theta_{23}=\frac{\pi}{4},\qquad
\delta=\frac{\pi}{2}\ \text{or}\ \frac{3\pi}{2}.\label{eq:Cl}
\end{equation}
The $\mu$--$\tau$ reflection symmetry was first introduced in the context of lepton mixing by Harrison and Scott \cite{ref1}, who proposed a mixing matrix of the form
\begin{equation}
U_{HS}=\left(\begin{array}{ccc}
u_1&u_2&u_3\\
v_1&v_2&v_3\\
v_1^*&v_2^*&v_3^*
\end{array}\right)
,\label{eq:CD}\end{equation}
where the elements of the first row, $u_i$, are real, while the elements of the second and third rows are complex conjugates of each other. A general formulation of $\mu$--$\tau$ reflection symmetry was subsequently developed in Ref.~\cite{prog}.\\
\indent~ The Type-I seesaw mechanism provides a natural framework for generating small neutrino masses through the introduction of heavy right-handed neutrinos. After integrating out these heavy degrees of freedom, the effective light-neutrino mass matrix is given by
\begin{equation}
M_\nu=-M_D M_R^{-1}M_D^T,\label{eq:vb}
\end{equation}
where $M_D$ and $M_R$ denote the Dirac neutrino mass matrix and the right-handed neutrino mass matrix, respectively. A particularly economical realization is the minimal seesaw model, in which only two right-handed neutrinos are introduced \cite{original}. Consequently, the light-neutrino mass matrix has rank two, implying that one of the three light neutrinos is massless. The combination of the minimal seesaw framework with flavor symmetries has been extensively studied as a possible explanation of the observed neutrino mixing pattern \cite{nnath,liu,xw,Nw, WG}.
\begin{table}[t]
\centering 
\begin{tabular}{l l l l l}
\hline
& Without SK\\
\hline
&Normal Order & & Inverted Order \\
 \hline
Parameter & Best-fit & $3\sigma$ & Best-fit & $3\sigma$\\
\hline
$\sin^2\theta_{12}$ & 0.307 & 0.275-0.345 & 0.308 & 0.275-0.345\\
$\sin^2\theta_{23}$ & 0.561 & 0.430-0.596 & 0.562 & 0.437-0.597\\
$\sin^2\theta_{13}$ & 0.02195 & 0.02023-0.02376 & 0.02224 & 0.02053-0.02397\\
$\delta$ & 177 & 96-422&  285 & 201-348\\
$\Delta m^2_{21} (\setminus10^{-5} e{V^2})$ & 7.49 & 6.92-8.05& 7.49& 6.92-8.05\\
$\Delta m^2_{32 (31)} (\setminus10^{-3} e{V^2})$ & 2.534 & 2.463-2.606& -2.510 & -2.584- (-2.438)\\
\hline
& With SK \\
\hline
Parameter & Best-fit & $3\sigma$ & Best-fit & $3\sigma$\\
\hline
$\sin^2\theta_{12}$ & 0.308 & 0.275-0.345 & 0.308 & 0.275-0.345\\
$\sin^2\theta_{23}$ & 0.470 & 0.435-0.586 & 0.550 & 0.440-0.584\\
$\sin^2\theta_{13}$ & 0.02215 & 0.02030-0.02388  & 0.02231 & 0.02060-0.02409\\
$\delta$ & 212 & 214-364&  274 & 201-335 \\
$\Delta m^2_{21} (\setminus10^{-5} e{V^2})$ & 7.49 & 6.92-8.05& 7.49& 6.92-8.05\\
$\Delta m^2_{32 (31)} (\setminus10^{-3} e{V^2})$ & 2.513 & 2.451-2.578& -2.484 & -2.547-(-2.421)\\
\hline
\end{tabular}
\caption{Best-fit values and $3\sigma$ allowed ranges of the neutrino oscillation parameters for NO and IO as per global analysis \cite{global2}.}
\end{table}

\indent~ Although $\mu$--$\tau$ reflection symmetry provides an appealing explanation for maximal atmospheric mixing and a Dirac CP phase close to $270^\circ$, the experimentally preferred values may indicate deviations from the exact symmetry limit. It is therefore important to investigate possible mechanisms that generate such deviations while retaining the predictive structure of the symmetry at a fundamental scale. In this work, we generate deviations from $\mu$--$\tau$ reflection symmetry through radiative corrections. We impose exact $\mu$--$\tau$ reflection symmetry at a high-energy scale, $\Lambda_{\mu\tau}$, and study its evolution toward the electroweak scale, $\Lambda_{EW}$, using the one-loop renormalization-group equations (RGEs). During this evolution, the effective neutrino mass matrix receives quantum corrections, which modify the neutrino masses, mixing angles, and CP phases at low energies.\\
\indent~ The present work is primarily based on our earlier study \cite{PD}, where we investigated radiative corrections to $\mu$--$\tau$ reflection symmetry in the minimal seesaw framework. We imposed exact symmetry at $\Lambda_{\mu\tau}=10^{14}~\mathrm{GeV}$ and consider its breaking through RG running to $\Lambda_{EW}=172.76~\mathrm{GeV}$, obtaining the low-energy neutrino mass matrix. By diagonalizing the resulting low-energy neutrino mass matrix, we obtained the RG-corrected expressions for the neutrino mass eigenvalues, mixing angles, and CP-violating phases in terms of the corresponding high-energy parameters. We then performed a numerical analysis within the MSSM, considering $\Lambda_s=1~\mathrm{TeV}$ and $\tan\beta=10$, $30$ and $50$.\\
\indent~ In the present work, we retain the analytical framework and numerical procedure developed in our earlier study and extend the analysis to investigate the effects on the radiative corrections to the low-energy neutrino parameters due the variations of the SUSY-breaking scale. The SUSY-breaking scale $\Lambda_s$ acts as an intermediate scale between the flavor-symmetry scale $\Lambda_{\mu\tau}$ and the electroweak scale $\Lambda_{EW}$. For $\Lambda_{\mu\tau}>\Lambda>\Lambda_s$, the effective theory is described by the MSSM, whereas for $\Lambda_s>\Lambda>\Lambda_{EW}$, it is described by the SM. Accordingly, we first evolve the neutrino parameters from $\Lambda_{\mu\tau}$ to $\Lambda_s$ using the high-energy input parameters specified at $\Lambda_{\mu\tau}$. The resulting parameters at $\Lambda_s$ are then used as inputs for the SM evolution from $\Lambda_s$ to $\Lambda_{EW}$, yielding the corresponding low-energy neutrino parameters. Since the precise scale of SUSY breaking remains unknown \cite{Ssy14, Ssy15}, we consider three representative values, $\Lambda_s=1~\mathrm{TeV}$, $7~\mathrm{TeV}$, and $14~\mathrm{TeV}$.\\
\indent~ To study the effects on the radiative corrections due to variations of the SUSY-breaking scale, we first adopt all the numerical results from our earlier study, which was performed for $\Lambda_s=1~\mathrm{TeV}$. We then repeat the numerical analysis for $\Lambda_s=7~\mathrm{TeV}$ and $14~\mathrm{TeV}$ using the same input parameters as those adopted for $\Lambda_s=1~\mathrm{TeV}$, in order to examine the effects of increasing the SUSY-breaking scale. We observe that most of the low-energy neutrino parameters increase with increasing $\Lambda_s$. For these higher SUSY-breaking scales, however, some of the resulting low-energy neutrino parameters are no longer compatible with the current experimental constraints. We therefore determine appropriate sets of high-energy input parameters for $\Lambda_s=7~\mathrm{TeV}$ and $14~\mathrm{TeV}$ that yield phenomenologically viable low-energy predictions. The input values of certain parameters, particularly the atmospheric mixing angle and CP phases, are constrained by $\mu$--$\tau$ reflection symmetry, while the remaining parameters, including the solar and reactor mixing angles and neutrino masses, are chosen based on the correlation studies.  Finally, from the predicted low-energy neutrino parameters for $\Lambda_s=1~\mathrm{TeV}$, $7~\mathrm{TeV}$, and $14~\mathrm{TeV}$, we systematically investigate
the effects of variation of SUSY-breaking scales on radiative corrections.\\
\indent~The rest of the paper is organized as follows. in section~2, we briefly review $\mu$--$\tau$ reflection symmetry and the minimal seesaw framework, and discuss the deviations from this symmetry induced by radiative corrections. We present analytical expressions for the radiatively corrected neutrino parameters at the electroweak scale for both normal and inverted mass orders. Section~3 presents the numerical analysis, focusing on the effects of variations of SUSY-breaking scale on the low-energy neutrino parameters for different values of $\tan\beta$. Finally, section~4 presents a summary and discussion of our results.

\section{Radiative breaking of $\mu$-$\tau$ reflection symmetry in the minimal seesaw}
\indent~ The $\mu$--$\tau$ reflection symmetry can be defined by interchanging the $\mu$ and $\tau$ elements of the lepton mixing matrix followed by complex conjugation. Mathematically, it can be expressed as  \cite{prog}
\begin{equation}
U=A_{\mu\tau}U^{*},
\label{eq:A}
\end{equation}
where $A_{\mu\tau}$ is the $\mu$--$\tau$ exchange operator,
\begin{equation}
 A_{\mu \tau} =\left(\begin{array}{ccc}
1&0&0\\
0&0&1\\
0&1&0
\end{array}\right).\label{eq:AB}
\end{equation}
For the standard parametrization of the lepton mixing matrix given in Eq.~(\ref{eq:BC}), this symmetry condition leads to the characteristic predictions
\begin{equation}
\theta_{23}=\frac{\pi}{4},
\qquad
\delta=\frac{\pi}{2}\ \text{or}\ \frac{3\pi}{2},
\qquad \rho,\ \sigma=0 \ \text{or}\ \frac{n\pi}{2},\ n=1,2..
\label{eq:CB}
\end{equation}
\indent~ In the present work, we adopt a specific realization of $\mu$--$\tau$ reflection symmetry that is consistent with the Harrison--Scott (HS) form of the lepton mixing matrix introduced in Eq.~(\ref{eq:CD}). Although imposing $\theta_{23}=\pi/4$ and $\delta=\pi/2$ or $3\pi/2$ reproduces the characteristic predictions of $\mu$--$\tau$ reflection symmetry, the resulting mixing matrix in the standard parametrization does not explicitly exhibit the HS form. In particular, its first-row elements are not, in general, simultaneously real. Since the HS form requires the first row to be real and the second and third rows to be complex conjugates of each other, it is necessary to retain the complete parametrization of the lepton mixing matrix, including the three unphysical phases. We therefore write
\begin{equation}
U=P_1VP,
\label{eq:BC1}
\end{equation}
where
\begin{equation}
P_1=\operatorname{Diag}
\left(e^{i\phi_1},e^{i\phi_2},e^{i\phi_3}\right),\label{eq:BC2}
\end{equation}
contains the three unphysical phases $\phi_1$, $\phi_2$, and $\phi_3$, while $V$ and $P$ are defined in Eqs.~(\ref{eq:AC}) and (\ref{eq:H}), respectively. Applying the $\mu$--$\tau$ reflection condition in Eq.~(\ref{eq:A}) to the complete parametrization yields the characteristic predictions for $\theta_{23}$, $\delta$, $\rho$, and $\sigma$ given in Eq.~(\ref{eq:CB}). In addition, the unphysical phases are also restricted to discrete values,
\begin{equation}
\phi_{i=1,\ 2,\ 3}=0 \ \text{or}\ \frac{n\pi}{2},\ n=1,2..
\label{eq:phases}
\end{equation}
To realize the explicit HS-type mixing matrix, we choose the Majorana and unphysical phases such that the first row of the resulting mixing matrix is entirely real. Since $\mu$--$\tau$ reflection symmetry permits two possible values of the Dirac CP phase, we consider the following two cases:
\begin{itemize}
\item \textbf{Case-I:} $\theta_{23}^{\mu\tau}=\pi/4$ and
$\delta^{\mu\tau}=\pi/2$,

\item \textbf{Case-II:} $\theta_{23}^{\mu\tau}=\pi/4$ and
$\delta^{\mu\tau}=3\pi/2$.
\end{itemize}
For Case-I, we choose \cite{duarah}
\begin{equation}
\rho^{\mu\tau}=\sigma^{\mu\tau}=\frac{3\pi}{2},
\qquad
\phi_1^{\mu\tau}=\frac{\pi}{2},
\qquad
\phi_2^{\mu\tau}=\phi_3^{\mu\tau}=0,
\label{eq:C}
\end{equation}
whereas for Case-II, we take \cite{duarah}
\begin{equation}
\rho^{\mu\tau}=\sigma^{\mu\tau}=\frac{\pi}{2},
\qquad
\phi_1^{\mu\tau}=\frac{3\pi}{2},
\qquad
\phi_2^{\mu\tau}=\phi_3^{\mu\tau}=0.
\label{eq:D}
\end{equation}
 With these choices, the corresponding $\mu$--$\tau$ reflection-symmetric mixing matrix obtained from Eq.~(\ref{eq:BC1}) takes the form \cite{duarah}
 \begin{equation}
U^{\mu\tau}= \left(\begin{array}{ccc}
c_{12}^{\mu\tau} c_{13}^{\mu\tau} &s_{12}^{\mu\tau} c_{13}^{\mu\tau} &s_{13}^{\mu\tau}\\
\frac{1}{\sqrt{2}}( c_{12}^{\mu\tau} s_{13}^{\mu\tau} \pm is_{12}^{\mu\tau})&\frac{1}{\sqrt{2}}(s_{12}^{\mu\tau}s_{13}^{\mu\tau}\mp ic_{12}^{\mu\tau})&\frac{1}{\sqrt{2}}c_{13}^{\mu\tau}\\
\frac{1}{\sqrt{2}}(c_{12}^{\mu\tau}s_{13}^{\mu\tau} \mp i s_{12}^{\mu\tau})&\frac{1}{\sqrt{2}}(s_{12}^{\mu\tau}s_{13}^{\mu\tau}\pm i c_{12}^{\mu\tau})&\frac{1}{\sqrt{2}}c_{13}^{\mu\tau}
\end{array}\right), \label{eq:AD}
\end{equation}
where the upper and lower signs correspond to Case-I and Case-II, respectively. The first row is entirely real, while the second and third rows are complex conjugates of each other. Thus, $U^{\mu\tau}$ explicitly realizes the HS form given in Eq.~(\ref{eq:CD}).\\
\indent~ The $\mu$--$\tau$ reflection symmetry of the lepton mixing matrix is equivalently reflected in the structure of the effective neutrino mass matrix. In the flavor basis in which the charged-lepton mass matrix is diagonal, the $\mu$--$\tau$ reflection-symmetric Majorana mass matrix can be written as
\begin{equation}
M_\nu^{\mu\tau} = \left(\begin{array}{ccc}
m_{ee} & m_{e\mu} &  m_{e\mu}^*\\
m_{e\mu} & m_{\mu \mu} & m_{\mu\tau}\\
 m_{e\mu}^* & m_{\mu\tau} &  m_{\mu \mu}^*
\end{array}\right)\label{eq:F}
\end{equation}
where $m_{ee}$ and $m_{\mu\tau}$ are real, while $m_{e\mu}$ and $m_{\mu\mu}$ are, in general, complex. The symmetry of the mass matrix can be expressed in terms of the $\mu$-$\tau$ exchange operator as
\begin{equation}
\left(A_{\mu\tau}M_\nu^{\mu\tau}A_{\mu\tau}\right)^*
=M_\nu^{\mu\tau}.
\label{eq:G}
\end{equation}
\indent~ The minimal seesaw provides an economical realization of the Type-I seesaw mechanism. In this framework, the Dirac neutrino mass matrix $M_D$ and the heavy Majorana mass matrix $M_R$ appearing in  Eq.~(\ref{eq:vb}) are $3\times2$ and $2\times2$ matrices, respectively. A brief discussion of the realization of $\mu$--$\tau$ reflection symmetry within the minimal seesaw framework was presented in our earlier work~\cite{PD}. In general, realizing the $\mu$--$\tau$ reflection symmetry in the effective light-neutrino Majorana mass matrix requires appropriate structures for $M_D$ and $M_R$. In the present work, we adopt the specific form of the Dirac mass matrix proposed in Ref.~\cite{nnath},
\begin{equation}
M_D = \left(
\begin{array}{cc}
a& a^{*} \\
b & c\\
c^{*} & b^{*}
\end{array}
\right), \label{eq:26}
\end{equation}
where $a$,\ $b$ and $c$ are complex elements. We consider a diagonal heavy Majorana mass matrix of the form
\begin{equation}
M_R = \left(
\begin{array}{cc}
M_1 & 0 \\
0 & M_2\\
\end{array}
\right), \label{eq:27}
\end{equation} 
where $M_1$ and $M_2$ denote the masses of the two heavy right-handed Majorana neutrinos. Substituting these forms of $M_D$ and $M_R$ into the seesaw relation yields an effective light-neutrino Majorana mass matrix with the $\mu$--$\tau$ reflection-symmetric structure given in Eq.~(\ref{eq:F}). Thus, the required reflection symmetry can be consistently realized within the minimal seesaw framework.\\
\indent~ A characteristic feature of the minimal seesaw model is that the effective light-neutrino mass matrix has rank two, implying that one of the three light-neutrino mass eigenvalues vanishes. Accordingly, we take $m_1=0$
for Normal Order (NO), while $m_3=0$
for Inverted Order (IO). The presence of a massless neutrino reduces the number of physical Majorana phases by one. In the NO scenario, we choose $\sigma$ as the physical Majorana phase, while $\rho$ can be removed by an appropriate rephasing associated with the massless state. In the IO scenario, the physically relevant Majorana phase is given by $\sigma'=\sigma-\rho.$ Thus, only one independent Majorana CP phase remains physically relevant in the minimal seesaw framework.\\
\indent~ The one-loop RGE for the effective Majorana neutrino mass matrix in Eq.(\ref{eq:vb}) is given by \cite{ chank,babu,casas,antusch,antusch1,chank1,ray}
\begin{equation}
16 \pi^2 \frac{dM_\nu}{dt}= \alpha M_\nu + C \left[ \lbrace(Y_l Y_l^{\dagger})M_\nu
+M_\nu (Y_l Y_l^{\dagger})^T \rbrace \right],\label{eq:cr}
\end{equation}
where $t$ stands for $\ln(\mu/\mu_{\circ})$ with $\mu$ being the renormalization scale, $Y_l$ is the charged lepton Yukawa coupling matrix and 
\begin{equation}
C =
\begin{cases}
-\dfrac{3}{2}, & \text{in SM},\\[4pt]
1, & \text{in MSSM},
\end{cases}
\qquad
\alpha \simeq
\begin{cases}
-3g_2^2 + 6y_t^2 + \lambda, & \text{in SM},\\[4pt]
-\dfrac{6}{5}g_1^2 - 6g_2^2 + 6y_t^2, & \text{in MSSM}.
\end{cases}
\label{eq:d}
\end{equation}
 with $g_{1,2}$, $y_t$ and $\lambda$ being the gauge coupling constants, top quark Yukawa coupling constant and SM quartic Higgs coupling constant respectively. After spontaneous symmetry breaking, the effective  mass matrix can be written as
 \begin{equation}
M_\nu =
\begin{cases}
\kappa v^2, & \text{in SM}\\[4pt]
\kappa v^2 \tan^2\beta/\left(1+\tan^2\beta \right), & \text{in MSSM}
\end{cases}\label{eq:dm}
 \end{equation}
 where $v= 174\ GeV$ denotes the vacuum expectation value of the SM Higgs field, and $\tan\beta$ represents the ratio of the vacuum expectation values of the two Higgs doublets in the MSSM. Here, $\kappa$ denotes the coefficient of the effective dimension-five Weinberg operator, which is given by
 \begin{equation}
O_5 =
\begin{cases}
 -(1/2)\kappa (\bar{l_L}H)(H^T l_L^c), & \text{in SM}\\[4pt]
-(1/2)\kappa (\mathbf{LH})(\mathbf{H L}) +\mathrm{h.c}, & \text{in MSSM}
\end{cases}\label{eq:dk}
 \end{equation}
 where $l_L$ denotes the SM lepton doublet, while $\mathbf{L}$ and $\mathbf{H}$ represent the lepton doublet and up-type Higgs superfield in the MSSM respectively. The integral solution of the Eq.(\ref{eq:cr}) is given by \cite{ingr1, ingr2}
\begin{equation}
 M_{\nu}(\Lambda_{EW}) = I_{\alpha} I_l M_{\nu}(\Lambda_{\mu\tau}) I_l,\label{eq:11}
\end{equation}
where $M_\nu(\Lambda_{EW})$ denotes the effective neutrino mass matrix at the electroweak scale, while $M_\nu(\Lambda_{\mu\tau})$ denotes the $\mu$--$\tau$ reflection-symmetric mass matrix at the flavor-symmetry scale $\Lambda_{\mu\tau}$. The factor $I_\alpha$ is given by
\begin{equation}
  \displaystyle I_\alpha = \exp \left[- \frac{C}{16 \pi^2} 
  \int_{\ln\left(\Lambda_{EW}/1GeV\right)}^{\ln\left(\Lambda_{\mu\tau}/1GeV\right)}\alpha(t)dt \right],\label{eq:12}
 \end{equation}
and $I_l=Diag\{I_e,I_{\mu},I_{\tau}\}$ with
\begin{equation}
   \displaystyle I_{e,\mu,\tau}  = \exp \left[- \frac{C}{16 \pi^2} 
              \int_{\ln\left(\Lambda_{EW}/1GeV\right)}^{\ln\left(\Lambda_{\mu\tau}/1GeV\right)} y_{e,\mu,\tau}^2(t)dt \right].\label{eq:13}
    \end{equation}
Since $y_e^2<<y_{\mu}^2<<y_{\tau}^2$, we may take the approximations: $I_e \approx 1$,
$I_{\mu}\approx 1$ and $I_{\tau}\approx 1+\epsilon$ such that
\begin{equation}
 \displaystyle \epsilon  = - \frac{C}{16 \pi^2} 
\int_{\ln\left(\Lambda_{EW}/1GeV\right)}^{\ln\left(\Lambda_{\mu\tau}/1GeV\right)} y_{\tau}^2(t)dt. \label{eq:14}
    \end{equation} 
Using these approximations together with the $\mu$--$\tau$ reflection-symmetric mass matrix at $\Lambda_{\mu\tau}$, the effective neutrino mass matrix at $\Lambda_{EW}$ takes the form
\begin{equation}
M_{\nu} =I_{\alpha} \left(\begin{array}{ccc}
 m_{ee} & m_{e\mu} & (1+\epsilon) m_{e \mu}^{*}\\
 m_{e\mu} & m_{\mu\mu} & (1+\epsilon)m_{\mu\tau}\\
  (1+\epsilon) m_{e \mu}^{*} & (1+\epsilon)m_{\mu\tau} & (1+\epsilon)^2  m_{\mu\mu}^{*}\\
   \end{array}\right).\label{eq:43}
\end{equation}
Keeping terms up to first order in $\epsilon$, this expression can be written as
\begin{equation}
    M_\nu \approx I_\alpha \left[ M_\nu^{\mu\tau}
    +\epsilon \Delta M_\nu\right],\label{eq:44}
\end{equation}
where  $\Delta M_\nu $ is given by
\begin{equation}
{\Delta M}_\nu = \left(\begin{array}{ccc}
 0 & 0 &  m_{e\mu}^{*}\\
 0 & 0 & m_{\mu\tau}\\
  m_{e\mu}^{*} & m_{\mu\tau} & 2 m_{\mu\mu}^{*} \\
 \end{array}\right).\label{eq:45}
\end{equation}
Thus, the term proportional to $\epsilon$ represents the leading radiative correction that breaks the $\mu$--$\tau$ reflection symmetry.
 The mass matrix in Eq.~(\ref{eq:44}) can be diagonalized by the lepton mixing matrix as
 \begin{equation}
U^{\dagger}M_{\nu}U^{*}
= D_{\nu}
= \left(\begin{array}{ccc}
m_1&0&0\\
0&m_2&0\\
0&0&m_3
\end{array}\right),\label{eq:8}
\end{equation}
where $m_{1}$, $m_{2}$, and $m_{3}$ denote the neutrino mass eigenvalues. The lepton mixing matrix can be decomposed as
\begin{equation}
    U= U^{\mu\tau} + \Delta U,\label{eq:46}
\end{equation}
where $U^{\mu\tau}$ denotes the $\mu$--$\tau$ reflection-symmetric mixing matrix that diagonalizes $M_\nu^{\mu\tau}$ as
\begin{equation}
\left( U^{\mu\tau}\right)^\dagger M_\nu^{\mu\tau}\left( U^{\mu\tau}\right)^*=D_\nu^{\mu\tau} = \left(\begin{array}{ccc}
m_1^{\mu\tau}&0&0\\
0&m_2^{\mu\tau}&0\\
0&0&m_3^{\mu\tau}
\end{array}\right),\label{eq:17}
\end{equation}
where $m_1^{\mu\tau}$, $m_2^{\mu\tau}$ and $m_3^{\mu\tau}$ denote the neutrino mass eigenvalues in the $\mu$--$\tau$ reflection symmetric limit. Here, $\Delta U$ characterizes the deviation from the $\mu$--$\tau$ reflection-symmetric mixing matrix. Substituting Eq.~(\ref{eq:46}) into Eq.~(\ref{eq:44}) and applying the diagonalization conditions to the resulting expression, while retaining terms up to first order in $\epsilon$, $\Delta U$, and $\Delta M_\nu$, we obtain
\begin{equation}
D_{\nu}\approx I_\alpha\left[ D_{\nu}^{\mu\tau} +\epsilon \left(U^{\mu\tau}\right)^{\dagger}{\Delta M}_\nu \left(U^{\mu\tau}\right)^{*} + D_{\nu}^{\mu\tau} \left(U^{\mu\tau}\right)^{T} (\Delta U)^{*}
 + {\Delta U}^{\dagger}U^{\mu\tau}D_{\nu}^{\mu\tau} \right].\label{eq:47}
\end{equation}
The diagonal elements of Eq.~(\ref{eq:47}) yield analytical expressions for the radiatively corrected neutrino mass eigenvalues, while the off-diagonal elements determine the corrections to the lepton mixing matrix. From the latter, analytical expressions for the mixing angles, the Jarlskog invariant $J$, and the effective Majorana mass $|\langle m\rangle_{ee}|$ can be derived. The Dirac and Majorana CP phases are subsequently determined from the resulting expressions for $J$ and $|\langle m\rangle_{ee}|$. The detailed algebraic derivation of these analytical expressions within the minimal seesaw framework for both the NO and IO scenarios was presented in our previous work~\cite{PD}. In the following, we present the analytical expressions relevant to the present analysis.
\subsection{Normal Order}
\indent~ We first consider the NO scenario with $m_1^{\mu\tau}=0$, for which the diagonal elements of Eq.~(\ref{eq:47}) yield the low-energy 
 neutrino mass eigenvalues as follows:
\begin{equation}
m_1\simeq 0,
\label{eq:48}
\end{equation}
\begin{equation}
m_2\simeq I_{\alpha}
\left[
1+\epsilon
\left\{
\left(s_{12}^{\mu\tau}\right)^2
\left(s_{13}^{\mu\tau}\right)^2
+\left(c_{12}^{\mu\tau}\right)^2
\right\}
\right]m_2^{\mu\tau},
\label{eq:49}
\end{equation}
and
\begin{equation}
m_3\simeq I_{\alpha}
\left[
1+\epsilon\left(c_{13}^{\mu\tau}\right)^2
\right]m_3^{\mu\tau}.
\label{eq:50}
\end{equation}
All quantities on the right-hand sides are evaluated at the high-energy scale $\Lambda_{\mu\tau}$. Equation~(\ref{eq:48}) shows that the massless state remains massless under the one-loop radiative corrections considered here.\\
\indent~ Retaining terms up to first order in $\epsilon$, the low-energy mixing angles are given by
\begin{equation}
\displaystyle \sin^2\theta_{13} \approx \left(s_{13}^{\mu\tau}\right)^2 - \epsilon \left(s_{13}^{\mu\tau}\right)^2 c_{13}^{\mu\tau} \left[\left(c_{12}^{\mu\tau}\right)^2  + \left(s_{12}^{\mu\tau}\right)^2 \Delta_{32}\right],\label{eq:62}
 \end{equation}
\begin{equation}
\displaystyle \sin^2\theta_{23} \approx \frac{1}{2} -\frac{\epsilon}{2}\left[ \left(s_{12}^{\mu\tau}\right)^2 +\left(c_{12}^{\mu\tau}\right)^2 \Delta_{32}^{-1}\right],\label{eq:63}
\end{equation}
\begin{equation}
\displaystyle \sin^2\theta_{12} \approx \left(s_{12}^{\mu\tau}\right)^2 - \epsilon \left(s_{12}^{\mu\tau}\right)^2 c_{12}^{\mu\tau} \left[ \left(c_{13}^{\mu\tau}\right)^2 -\left(s_{13}^{\mu\tau}\right)^2 \Delta_{32}\right],
\label{eq:64}
\end{equation}
where 
 $\displaystyle\Delta_{32}= \frac{m_3^{\mu\tau} + m_2^{\mu\tau}}{m_3^{\mu\tau} - m_2^{\mu\tau}}$. The radiative correction to CP violation is conveniently described through the Jarlskog invariant,
\begin{equation}
 \displaystyle J\simeq \pm J_0^{\mu\tau}\ \mp \epsilon J_1^{\mu\tau},
  \label{eq:65}
\end{equation}
where 
\begin{equation}
   J_0^{\mu\tau}= \frac{1}{2}s_{12}^{\mu\tau}s_{13}^{\mu\tau}\left(c_{13}^{\mu\tau}\right)^2 c_{12}^{\mu\tau},\label{eq:66}
\end{equation}
and 
\begin{equation}
\begin{aligned}
    J_1^{\mu\tau}&= \frac{1} {2} \bigl[ \frac{1}{\sqrt{2}} \left(\left(s_{13}^{\mu\tau}\right)^2  -\left[ 1 + \left(s_{12}^{\mu\tau}\right)^2\right]\left(c_{13}^{\mu\tau}\right)^2 \right)\\& - \left[ 1
- \Delta_{32}^{-1}\right]\left(s_{12}^{\mu\tau}\right)^2 \left(c_{13}^{\mu\tau}\right)^2 - \frac{1}{\sqrt{2}}\left[ 2  - \Delta_{32} -\Delta_{32}^{-1}\right]c_{12}^{\mu\tau} s_{13}^{\mu\tau} s_{12}^{\mu\tau} \\& - \frac{1}{2} \left[ \Delta_{32}^{-1}\right]
s_{13}^{\mu\tau} \bigr] s_{12}^{\mu\tau}\left(c_{13}^{\mu\tau}\right)^2 s_{13}^{\mu\tau} c_{12}^{\mu\tau}.
    \end{aligned}\label{eq:67}
\end{equation}
 The effective Majorana mass, which is relevant for neutrinoless double-beta decay, takes the form
\begin{equation}
   |\langle m \rangle_{ee}|\simeq I_\alpha \vert \langle m_{ee} \rangle_0^{\mu\tau}  + \epsilon \ \langle m_{ee} \rangle_1^{\mu\tau} \vert,\label{eq:68}
\end{equation}
where the zeroth-order contribution is
\begin{equation}
    \langle m_{ee} \rangle_0^{\mu\tau}=  \left(s_{12}^{\mu\tau}\right)^2 \left(c_{13}^{\mu\tau}\right)^2 m_2^{\mu\tau} + \left(s_{13}^{\mu\tau}\right)^2m_3^{\mu\tau} \label{eq:69}
\end{equation}
and the first-order correction is
\begin{equation}
    \begin{aligned}
        \langle m_{ee} \rangle_1^{\mu\tau}= & \left(s_{13}^{\mu\tau}\right)^2 \left(c_{13}^{\mu\tau}\right)^2\left[ \left(s_{12}^{\mu\tau}\right)^4 m_2^{\mu\tau} + m_3^{\mu\tau}\right]\\&
       + \left(c_{12}^{\mu\tau}\right)^2 \left(c_{13}^{\mu\tau}\right)^2\left[ \left(s_{12}^{\mu\tau}\right)^2 m_2^{\mu\tau}-\left(s_{13}^{\mu\tau}\right)^2m_3^{\mu\tau} \right]\\&
       + \left(s_{12}^{\mu\tau}\right)^2 \left(c_{13}^{\mu\tau}\right)^2\left[ \left(s_{13}^{\mu\tau}\right)^2\left( m_2^{\mu\tau}- \left(s_{12}^{\mu\tau}\right)^2 m_3^{\mu\tau}     \right)\Delta_{32}\right]\\&
       + \left(c_{12}^{\mu\tau}\right)^2 \left(c_{13}^{\mu\tau}\right)^2\left[\left(s_{12}^{\mu\tau}\right)^2  \left(c_{13}^{\mu\tau}\right)^2m_2^{\mu\tau}\right].
    \end{aligned}\label{eq:70}
\end{equation}
\indent~ The Dirac CP phase can then be extracted by combining the radiative corrections to the Jarlskog invariant and the mixing angles. For the two symmetry cases considered in this work, Case-I and Case-II, we obtain 
\begin{equation}
  \displaystyle   \delta^I/\delta^{II}=(\pi/2)/(3\pi/2)\ \mp \epsilon \left(\frac{J_1^{\mu\tau}+ J_2^{\mu\tau}}{J_0^{\mu\tau}} \right),\label{eq:71}
\end{equation}
with
\begin{equation}
\begin{aligned}
\displaystyle J_2^{\mu\tau}=&  \frac{1}{4} \bigl[  s_{12}^{\mu\tau} c_{12}^{\mu\tau} c_{13}^{\mu\tau}\left(\left(c_{12}^{\mu\tau}\right)^2+ \left(s_{12}^{\mu\tau}\right)^2 \Delta_{32}^{-1}\right) \left(\left(c_{13}^{\mu\tau}\right)^2-2 \left(s_{13}^{\mu\tau}\right)^2
\right)\\&
+ s_{12}^{\mu\tau} s_{13}^{\mu\tau} \left(c_{13}^{\mu\tau}\right)^2 \left( \left(c_{13}^{\mu\tau}\right)^2-\left(s_{13}^{\mu\tau}\right)^2\Delta_{32}
\right) \left(\left(c_{12}^{\mu\tau}\right)^2- \left(s_{12}^{\mu\tau}\right)^2
\right)\bigr]. \end{aligned}\label{eq:72}
\end{equation}
Here, $J_0^{\mu\tau}$ and $J_1^{\mu\tau}$ are given in Eqs.~(\ref{eq:66}) and (\ref{eq:67}), respectively. The low-energy Majorana CP phase in the NO scenario is obtained by combining the radiative correction to the effective Majorana mass with those to the mixing parameters and the Dirac CP phase. We find
\begin{equation}
\displaystyle\sigma^I/\sigma^{II}=(3\pi/2)/(\pi/2) + \epsilon \left[
\frac{\langle m_{ee} \rangle_1^{\mu\tau}}{2\langle m_{ee} \rangle_0^{\mu\tau}} \pm \left(\frac{J_1^{\mu\tau}+ J_2^{\mu\tau}}{J_0^{\mu\tau}} \right)\right]. \label{eq:73}
\end{equation}
 \indent~ The corresponding corrections to the unphysical phases are obtained from the elements of the radiatively corrected mixing matrix. For $\phi_1$, we obtain
\begin{equation}
\begin{aligned}
    \displaystyle \phi_1^I/\phi_1^{II}&= (\pi/2)/(3\pi/2)\ \mp \epsilon \left(\frac{J_1^{\mu\tau}+ J_2^{\mu\tau}}{J_0^{\mu\tau}} \right) + \\& \arctan \left[\frac{\mp \frac{\displaystyle\epsilon}{2}\left[\Delta_{32}^{-1}-
 1\right]s_{12}^{\mu\tau} c_{12}^{\mu\tau}\left(c_{13}^{\mu\tau}\right)^2 }{s_{13}^{\mu\tau}- \frac{\displaystyle\epsilon}{2} \left[ \left(s_{12}^{\mu\tau}\right)^2 \Delta_{32}+
\left(c_{12}^{\mu\tau}\right)^2 \right] s_{13}^{\mu\tau}\left(c_{13}^{\mu\tau}\right)^2}  \right], \label{eq:74}
\end{aligned}
\end{equation}
while the remaining two unphysical phases are given by
\begin{equation}
\displaystyle \phi_2^I/\phi_2^{II} = \arctan \left[\frac{\pm \frac{\displaystyle\epsilon}{2}\left[\Delta_{32}-
 2+\Delta_{32}^{-1}-\right]s_{12}^{\mu\tau} c_{12}^{\mu\tau}s_{13}^{\mu\tau}}{1+ \frac{\displaystyle\epsilon}{2} \left[ \left(s_{12}^{\mu\tau}\right)^2 \Delta_{32}+
\left(c_{12}^{\mu\tau}\right)^2  \right] \left(s_{13}^{\mu\tau}\right)^2-\left[ \left(c_{12}^{\mu\tau}\right)^2 \Delta_{32}^{-1}+
\left(s_{12}^{\mu\tau}\right)^2  \right]}  \right],\label{eq:75}
\end{equation}
\begin{equation}
\displaystyle \phi_3^I/\phi_3^{II}=  \arctan \left[\frac{\mp \frac{\displaystyle\epsilon}{2}\left[\Delta_{32}-\Delta_{32}^{-1}\right]s_{12}^{\mu\tau} c_{12}^{\mu\tau}s_{13}^{\mu\tau}}{1+ \frac{\displaystyle\epsilon}{2} \left[ \left(s_{12}^{\mu\tau}\right)^2 \Delta_{32}+
\left(c_{12}^{\mu\tau}\right)^2  \right] \left(s_{13}^{\mu\tau}\right)^2+\left[ \left(c_{12}^{\mu\tau}\right)^2 \Delta_{32}^{-1}+
\left(s_{12}^{\mu\tau}\right)^2 \right]}  \right],\label{eq:76}
\end{equation} 
In all of the above expressions, the $'+'$ and $'-'$ signs correspond to Case-I and Case-II, respectively.
\subsection{Inverted Order: $m_3 < m_1 < m_2$}
\indent~Proceeding analogously to the NO case, the analytical expressions for the low-energy parameters in the IO scenario are obtained from Eq.~(\ref{eq:47}). Taking $m_3=0$, as required in the minimal seesaw framework, the diagonal elements of Eq.~(\ref{eq:47}) yield
\begin{equation}
m_3 \simeq 0,\label{eq:77}
\end{equation}
showing that the vanishing mass eigenvalue remains unchanged under one-loop radiative corrections. The other two non-zero neutrino mass eigenvalues are given by
\begin{equation}
m_1 \simeq I_{\alpha} \left[ 1 + \epsilon \left[ \left( c_{12}^{\mu\tau}\right)^2 \left( s_{13}^{\mu\tau}\right)^2 +\left( s_{12}^{\mu\tau}\right)^2 \right] \right] m_{1}^{\mu\tau},\label{eq:78}
\end{equation}
\begin{equation}
 m_2 \simeq I_{\alpha} \left[ 1 + \epsilon \left[ \left( s_{12}^{\mu\tau}\right)^2 \left( s_{13}^{\mu\tau}\right)^2 + \left( c_{12}^{\mu\tau}\right)^2 \right] \right] m_{2}^{\mu\tau}.\label{eq:79}
\end{equation}
The corresponding low-energy mixing angles are
\begin{equation}
\displaystyle \sin^2\theta_{13} \approx \left(s_{13}^{\mu\tau}\right)^2 - \epsilon \left(s_{13}^{\mu\tau}\right)^2 c_{13}^{\mu\tau} ,\label{eq:91}
 \end{equation}
\begin{equation}
\displaystyle \sin^2\theta_{23} \approx \frac{1}{2} + \frac{\epsilon}{2},\label{eq:92}
\end{equation}
\begin{equation}
\displaystyle \sin^2\theta_{12} \approx \left(s_{12}^{\mu\tau}\right)^2 - \epsilon \left(s_{12}^{\mu\tau}\right)^2 c_{12}^{\mu\tau} \left(c_{13}^{\mu\tau}\right)^2 \Delta_{21},
\label{eq:93}
\end{equation}
where $\displaystyle \Delta_{21}= \frac{m_2^{\mu\tau} + m_1^{\mu\tau}}{m_2^{\mu\tau} - m_1^{\mu\tau}}$. The corrections to the Jarlskog invariant and the effective Majorana mass have the same form as those given in Eqs.~(\ref{eq:67}) and (\ref{eq:68}), respectively, with
\begin{equation}
\begin{aligned}
 \displaystyle J_1^{\mu\tau}= & \frac{1}{2\sqrt{2}} \left[\Delta_{21}^{-1}\left(s_{13}^{\mu\tau}\right)^2  -\left[ -1 + \Delta_{21}\left(s_{12}^{\mu\tau}\right)^2\right]\left(c_{13}^{\mu\tau}\right)^2 \right] \\ &  
 - \frac{1}{4} \left[ -1 +\Delta_{21}^{-1} \right]
s_{13}^{\mu\tau}  s_{12}^{\mu\tau}\left(c_{13}^{\mu\tau}\right)^2 s_{13}^{\mu\tau} c_{12}^{\mu\tau},
\end{aligned}\label{eq:94}
\end{equation}

\begin{equation}
    \left(\langle m \rangle_{ee} \right)_0^{\mu\tau}= \left(c_{12}^{\mu\tau}\right)^2 \left(c_{13}^{\mu\tau}\right)^2 m_1^{\mu\tau}+ \left(s_{12}^{\mu\tau}\right)^2 \left(c_{13}^{\mu\tau}\right)^2 m_2^{\mu\tau},\label{eq:95}
\end{equation}
and 
\begin{equation}
    \begin{aligned}
        \left(\langle m \rangle_{ee} \right)_1^{\mu\tau} = & \left(s_{13}^{\mu\tau}\right)^2 \left(c_{13}^{\mu\tau}\right)^2\left[\left(c_{12}^{\mu\tau}\right)^4 m_1^{\mu\tau} + \left(s_{12}^{\mu\tau}\right)^4 m_2^{\mu\tau} \right]\\&
       + \left(c_{12}^{\mu\tau}\right)^2 \left(c_{13}^{\mu\tau}\right)^2\left[ \left(s_{12}^{\mu\tau}\right)^2\left( m_1^{\mu\tau}+ m_2^{\mu\tau}     \right)\right]\\&
       + \left(s_{12}^{\mu\tau}\right)^2 \left(c_{13}^{\mu\tau}\right)^2\left[\left(c_{12}^{\mu\tau}\right)^2 \left(c_{13}^{\mu\tau}\right)^2 m_1^{\mu\tau} \Delta_{21} - \left(s_{13}^{\mu\tau}\right)^2 m_2^{\mu\tau}\right]\\&
       + \left(c_{12}^{\mu\tau}\right)^2 \left(c_{13}^{\mu\tau}\right)^2\left[-\left(s_{13}^{\mu\tau}\right)^2 m_1^{\mu\tau} -\left(s_{12}^{\mu\tau}\right)^2  \left(c_{13}^{\mu\tau}\right)^2m_2^{\mu\tau} \Delta_{21}\right].\label{eq:96}
    \end{aligned}
\end{equation}
The corresponding expressions for the Dirac CP phase in Cases I and II are
\begin{equation}
  \displaystyle   \delta^I/\delta^{II}=(\pi/2)/(3\pi/2)\ \mp \epsilon \left(\frac{J_1^{\mu\tau}+ J_2^{\mu\tau}}{J_0^{\mu\tau}} \right),\label{eq:97}
\end{equation}
where
\begin{equation}
\begin{aligned}
\displaystyle J_2^{\mu\tau}=&  \frac{1}{2} \left[  \left(s_{12}^{\mu\tau}\right)^2 s_{13}^{\mu\tau} \left(c_{13}^{\mu\tau}\right)^4 \Delta_{21}-s_{13}^{\mu\tau} \left(c_{12}^{\mu\tau}\right)^2\left(c_{13}^{\mu\tau}\right)^4\Delta_{21}- 2 \left(s_{13}^{\mu\tau}\right)^3 c_{13}^{\mu\tau}s_{12}^{\mu\tau}c_{12}^{\mu\tau}\right].\end{aligned}\label{eq:98}
\end{equation}
Here, $J_0^{\mu\tau}$ and $J_1^{\mu\tau}$ are given in Eqs.~(\ref{eq:66}) and (\ref{eq:94}), respectively. Furthermore, the corresponding expression for the physical Majorana phase is
\begin{equation}
\displaystyle(\sigma')^I/(\sigma')^{II}=(\sigma^I/\sigma^{II})-(\rho^I/\rho^{II})=\pm \epsilon\left[1+\frac{1}{2}\left((s_{13}^{\mu\tau})^2-\frac{ \left(\langle m \rangle_{ee} \right)_1^{\mu\tau}}{ \left(\langle m \rangle_{ee} \right)_0^{\mu\tau}} \right) \right],\label{eq:99}
\end{equation}
The expression for the unphysical phase $\phi_1$ is analogous to that for the Dirac CP phase given in Eq.~(\ref{eq:97}). In the IO case, the remaining unphysical phases vanish, as discussed in detail in Ref.~\cite{PD}.
\section{Numerical investigation of effects of variation of SUSY-breaking scale}
\indent~We now perform a numerical analysis to investigate the effects of variation of SUSY-breaking scale $\Lambda_s$, on the radiative corrections to the low-energy neutrino parameters. The low-energy observables are obtained using the analytical expressions derived in the preceding section, which relate the low-energy neutrino parameters to their corresponding high-energy values. The effects of radiative corrections in these expressions are incorporated through the high-energy parameters $I_\alpha$ and $\epsilon$.
\indent~We impose $\mu$--$\tau$ reflection symmetry at the high-energy scale $\Lambda_{\mu\tau}=10^{14}$ GeV and take the neutrino parameters at this scale as input. The parameters are evolved down to the electroweak scale, $\Lambda_{\rm EW}=m_t=172.76$ GeV. Since the effective theory changes at the SUSY-breaking scale, the evolution proceeds in two stages: the MSSM governs the running for $\Lambda_{\mu\tau}>\Lambda>\Lambda_s$, while the SM governs the running for $\Lambda_s>\Lambda>\Lambda_{\rm EW}$. \\
\indent~In our previous analysis \cite{PD}, we considered $\Lambda_s=1$ TeV for $\tan\beta=10,\ 30,\ 50$. In the present work, we extend the analysis to three representative SUSY-breaking scales, $\Lambda_s=1\ TeV$, $7\ TeV$ and $14\ TeV$, while retaining the same three values of $\tan\beta$. For each combination of $\Lambda_s$ and $\tan\beta$, the corresponding values of $I_\alpha$ and $\epsilon$ are obtained following Ref.~\cite{pegu}.These values are subsequently substituted into the relevant analytical expressions to determine the low-energy neutrino masses, mixing angles, and CP phases. The detailed of the numerical estimation of $I_\alpha$ and $\epsilon$ is not presented in this paper; their numerical values for the different choices of $\Lambda_s$ and $\tan\beta$ are presented directly in Table~2.\\
\indent~ 
The high-energy input values of the neutrino masses, $\theta_{12}^{\mu\tau}$, and $\theta_{13}^{\mu\tau}$ are determined through a correlation analysis, which is presented below. In contrast, the high-energy value of $\theta_{23}^{\mu\tau}$ and the CP phases are fixed by the $\mu$--$\tau$ reflection symmetry, following the conditions specified in Eqs.~(\ref{eq:C}) and (\ref{eq:D}) for Case-I and Case-II, respectively. For a given $\tan\beta$, a common set of high-energy input parameters is initially considered for the three values of $\Lambda_s$. If the resulting low-energy predictions for a particular $\Lambda_s$ are incompatible with the observational constraints, the high-energy inputs are adjusted accordingly.\\
\indent~ The analysis is performed separately for the NO and IO scenarios. For each scenario and each value of $\tan\beta$, we determine the low-energy neutrino masses and neutrino parameters for all three SUSY-breaking scales. The resulting predictions are then compared to examine the effects of radiative corrections arising from variations in the SUSY-breaking scale.
\begin{table}[t]
\centering
\begin{tabular}{lccc}
\hline
 & & $\tan\beta=10$ \\
\hline
Parameter & $1\ TeV$ & $7\ TeV$ & $14\ TeV$ \\
\hline
$I_\alpha$ & $0.885378$ & $0.931968$ & $0.945316$ \\

$\epsilon$ &$-0.001314$  & $-0.001271$ & $-0.001250$ \\
\hline
 & & $\tan\beta=30$ \\
\hline
$I_\alpha$ &  $0.884058$ & $0.932113$ & $0.945856$  \\

$\epsilon$   & $-0.012505$ & $-0.012031$ & $-0.011823$ \\
\hline
 &&$\tan\beta=50$ \\
\hline
$I_\alpha$ &  $0.855389$  & $0.913826$ & $0.938022$ \\

$\epsilon$ & $-0.042815$& $-0.040270$ & $-0.039189$ \\
\hline
\end{tabular}
\caption{Values of $I_\alpha$ and $\epsilon$ for $\tan\beta=10$, $30$, and $50$ with $\Lambda_s=1\ TeV$, $7\ TeV$ and $14\ TeV$.}
\label{tab:Ialpha_epsilon}
\end{table}

\subsection{Normal Order}
\indent~We first consider the NO scenario, characterized by $m_1^{\mu\tau}=0$ and $m_2^{\mu\tau}<m_3^{\mu\tau}$. Using the analytical expressions Eqs.(\ref{eq:48})-(\ref{eq:50}), (\ref{eq:62})-(\ref{eq:64}), (\ref{eq:67})-(\ref{eq:68}) and (\ref{eq:71})-(\ref{eq:76}), we determine the low-energy neutrino parameters at $\Lambda_{\rm EW}$ from the corresponding high-energy parameters defined at the $\Lambda_{\mu\tau}$ scale. To determine the appropriate ranges of the high-energy input parameters, we perform correlation analyses between the high-energy neutrino parameters and their corresponding low-energy parameters. Specifically, we study the correlations between the high-energy mass eigenvalues $m_i^{\mu\tau}$ $(i=2,3)$ and their corresponding low-energy values $m_i$, as well as between the high-energy mixing angles $\sin^2\theta_{ij}^{\mu\tau}$ $(ij=12,13)$ and the corresponding low-energy mixing angles $\sin^2\theta_{ij}$. The experimentally allowed $3\sigma$ ranges of the low-energy observables are imposed in these correlation plots, from which the corresponding allowed ranges of the high-energy parameters are extracted. The correlation analyses are performed for the three representative SUSY-breaking scales, $\Lambda_s=1~{\rm TeV}$, $7~{\rm TeV}$, and $14~{\rm TeV}$, and for $\tan\beta=10$, $30$ and $50$. The correlation plots for $\Lambda_s=1~{\rm TeV}$ and $\tan\beta=10$, $30$, and $50$ have already been presented in Ref.~\cite{PD} and are therefore not reproduced here. The relevant correlation plots for $\Lambda_s=7~{\rm TeV}$ and $14~{\rm TeV}$ are presented in Figs.~1(a)-(d), 2(a)-(d), 3(a)-(d), 4(a)-(d), 5(a)-(d) and 6(a)-(d). The allowed ranges of the high-energy parameters $m_2^{\mu\tau}$, $m_3^{\mu\tau}$, $\theta_{12}^{\mu\tau}$, and $\theta_{13}^{\mu\tau}$, obtained from the correlation analyses, are presented in Table~3. The high-energy values of $\theta_{23}^{\mu\tau}$ and the CP phases for Case-I and Case-II are fixed by the $\mu$--$\tau$ reflection symmetry conditions given in Eqs.~(\ref{eq:C})--(\ref{eq:D}). Using these high-energy input parameters in the relevant analytical expressions, we calculate the corresponding low-energy neutrino masses and mixing parameters. Subsequently, we investigate the effects of varying the SUSY-breaking scale, $\Lambda_s$, on the radiative corrections to the low-energy neutrino parameters.\\
\indent~ Let us first discuss the numerical results obtained for $\tan\beta=10$ for all three SUSY-breaking scales. These results are presented in Table~4, which summarizes the high-energy input parameters and the corresponding low-energy predictions for the three choices of $\Lambda_s$. It is worth noting that the predicted low-energy neutrino masses and mixing angles are identical for Case-I and Case-II, whereas the CP phases, Jarlskog invariant $J$, and effective Majorana mass $|\langle m\rangle_{ee}|$ differ between the two cases. Accordingly, the low-energy predictions for these parmeters are presented separately for Case-I and Case-II in the last two horizontal blocks of the table.

The numerical analysis for $\Lambda_s=1~\mathrm{TeV}$ was previously carried out in Ref.~\cite{PD}. To facilitate a direct comparison with the results obtained for larger SUSY-breaking scales, namely $\Lambda_s=7~\mathrm{TeV}$ and $14~\mathrm{TeV}$, the corresponding results, including the high-energy input parameters and low-energy predictions, are reproduced in Table~4. For the analysis at $\Lambda_s=7~\mathrm{TeV}$ and $14~\mathrm{TeV}$, we retain the same high-energy input parameters adopted for $\Lambda_s=1~\mathrm{TeV}$ and calculate the corresponding low-energy predictions. For the fixed high-energy inputs $m_2^{\mu\tau}=0.0096~\mathrm{eV}$ and $m_3^{\mu\tau}=0.0565~\mathrm{eV}$, the predicted low-energy masses are $m_2=0.009392~\mathrm{eV}$ and $m_3=0.054025~\mathrm{eV}$ for $\Lambda_s=7~\mathrm{TeV}$, while for $\Lambda_s=14~\mathrm{TeV}$, they become $m_2=0.009616~\mathrm{eV}$ and $m_3=0.055313~\mathrm{eV}$. This indicates that both neutrino mass eigenvalues increase with increasing $\Lambda_s$. The corresponding sums of neutrino masses are $\sum_i m_i=0.063417~\mathrm{eV}$ and $0.064929~\mathrm{eV}$ for $\Lambda_s=7~\mathrm{TeV}$ and $14~\mathrm{TeV}$, respectively, which remain comfortably below the cosmological upper bound of $0.12~\mathrm{eV}$. In contrast, the mass-squared differences exhibit a more pronounced dependence on the SUSY-breaking scale. We obtain $\Delta m_{21}^2=8.82\times10^{-5}~\mathrm{eV}^2$ and $\Delta m_{31}^2=2.92\times10^{-3}~\mathrm{eV}^2$ for $\Lambda_s=7~\mathrm{TeV}$, whereas for $\Lambda_s=14~\mathrm{TeV}$, the corresponding values are $\Delta m_{21}^2=9.25\times10^{-5}~\mathrm{eV}^2$ and $\Delta m_{31}^2=3.10\times10^{-3}~\mathrm{eV}^2$. Thus, increasing $\Lambda_s$ shifts the predicted mass-squared differences away from their experimentally preferred ranges, with the predictions for both larger SUSY-breaking scales becoming incompatible with the allowed $3\sigma$ ranges. The mixing angles, on the other hand, exhibit a comparatively mild dependence on $\Lambda_s$. For $\Lambda_s=7~\mathrm{TeV}$ and $14~\mathrm{TeV}$, we obtain $\sin^2\theta_{12}=0.31364$ and $0.31365$, respectively, while the corresponding values of $\sin^2\theta_{13}$ are $0.02235$ and $0.02236$. The variation in $\sin^2\theta_{12}$ is slightly more pronounced than that in $\sin^2\theta_{13}$, although both remain compatible with the corresponding experimental constraints. For the atmospheric mixing angle, we obtain $\sin^2\theta_{23}=0.50007$ and $0.50008$ for $\Lambda_s=7~\mathrm{TeV}$ and $14~\mathrm{TeV}$, respectively. This represents only a small radiative deviation from the high-energy value $\sin^2\theta_{23}^{\mu\tau}=0.5$, corresponding to a slight shift into the second octant. The CP phases also exhibit a weak dependence on the SUSY-breaking scale. For Case-I, the predicted values are $\delta=90.0003^\circ$ and $\sigma=269.9995^\circ$ for $\Lambda_s=7~\mathrm{TeV}$, whereas for $\Lambda_s=14~\mathrm{TeV}$, they become $\delta=90.0004^\circ$ and $\sigma=269.9994^\circ$. For Case-II, we obtain $\delta=269.9997^\circ$ and $\sigma=90.0003^\circ$ for $\Lambda_s=7~\mathrm{TeV}$, while the corresponding values for $\Lambda_s=14~\mathrm{TeV}$ are $\delta=269.9996^\circ$ and $\sigma=90.0004^\circ$. These results indicate that radiative corrections induce only very small deviations of the CP phases from their respective $\mu$--$\tau$ reflection-symmetric values. For Case-I, $\delta$ increases slightly with increasing $\Lambda_s$, while $\sigma$ decreases. In Case-II, the opposite trend is observed, with $\delta$ decreasing and $\sigma$ increasing slightly. The unphysical phase $\phi_1$ exhibits a dependence on $\Lambda_s$ similar to that of $\delta$ in the respective cases, whereas $\phi_2$ and $\phi_3$ remain unchanged. The Jarlskog invariant and the effective Majorana mass also exhibit a dependence on the SUSY-breaking scale. The values of $J$ remain close to $\pm 0.033$, with opposite signs for Case-I and Case-II. Meanwhile, the predicted values of $|\langle m\rangle_{ee}|$ increase from approximately $0.0037~\mathrm{eV}$ at $\Lambda_s=1~\mathrm{TeV}$ to $0.0042~\mathrm{eV}$ at $\Lambda_s=14~\mathrm{TeV}$.

Overall, these results indicate that increasing the SUSY-breaking scale enhances the radiative corrections, leading to larger deviations of the low-energy neutrino parameters from their corresponding high-energy values. While the neutrino masses and mixing angles show different degrees of sensitivity to $\Lambda_s$, the mass-squared differences exhibit the most significant changes, resulting in a loss of compatibility with the experimental $3\sigma$ ranges at the larger SUSY-breaking scales.

\begin{figure}[t]
\centering

\includegraphics[width=0.46\textwidth]{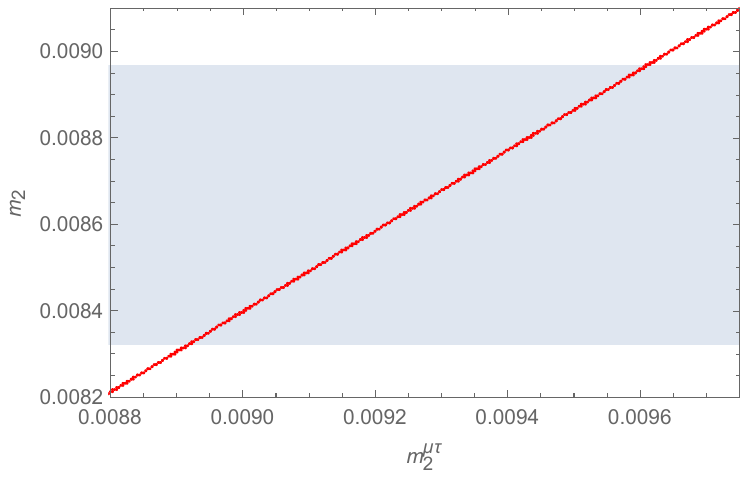}
\hspace{0.02\textwidth}
\includegraphics[width=0.46\textwidth]{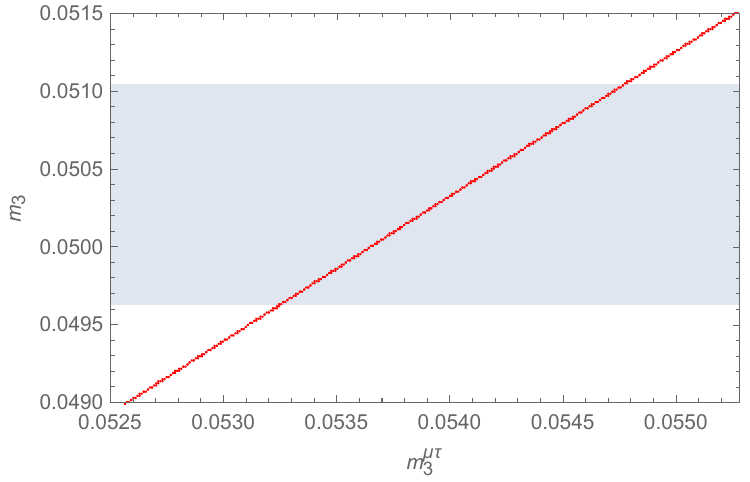}

\vspace{0.1cm}

\makebox[0.46\textwidth]{(a)}
\hspace{0.02\textwidth}
\makebox[0.46\textwidth]{(b)}

\vspace{0.3cm}

\includegraphics[width=0.46\textwidth]{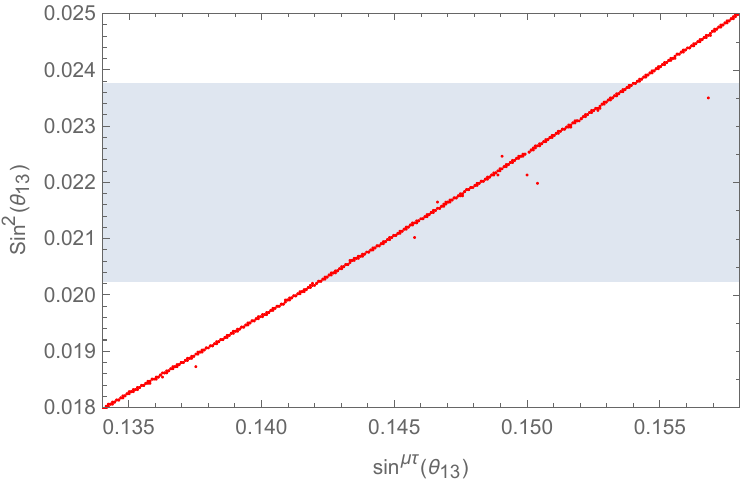}
\hspace{0.02\textwidth}
\includegraphics[width=0.46\textwidth]{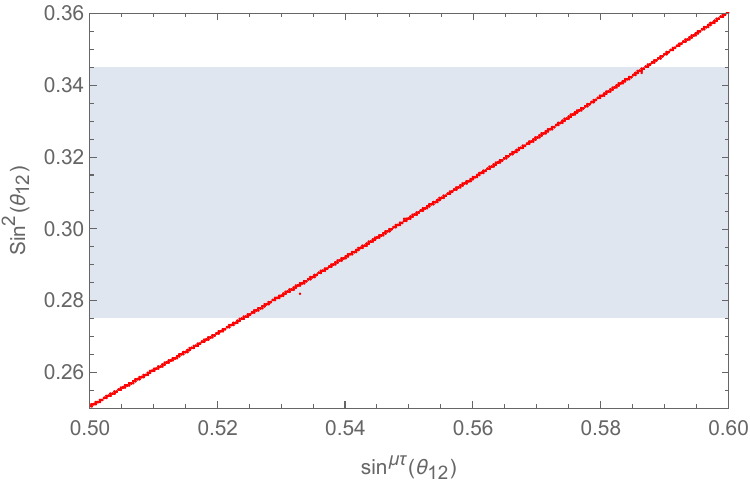}

\vspace{0.1cm}

\makebox[0.46\textwidth]{(c)}
\hspace{0.02\textwidth}
\makebox[0.46\textwidth]{(d)}

\caption{Correlation plots between (a) $m_2$ and $m_2^{\mu\tau}$ (b) $m_3$ and $m_3^{\mu\tau}$, (c) $\sin^2\theta_{13}$ and $\sin^2\theta_{13}^{\mu\tau}$ and (d) $\sin^2\theta_{12}$ and $\sin^2\theta_{12}^{\mu\tau}$ for $\tan\beta=10$ with $\Lambda_s=7\,\mathrm{TeV}$ for the case of NO. The horizontal blue band in each figure represents the $3\sigma$ allowed range of the concerned parameters.}
\end{figure}
\begin{figure}[t]
\centering

\includegraphics[width=0.46\textwidth]{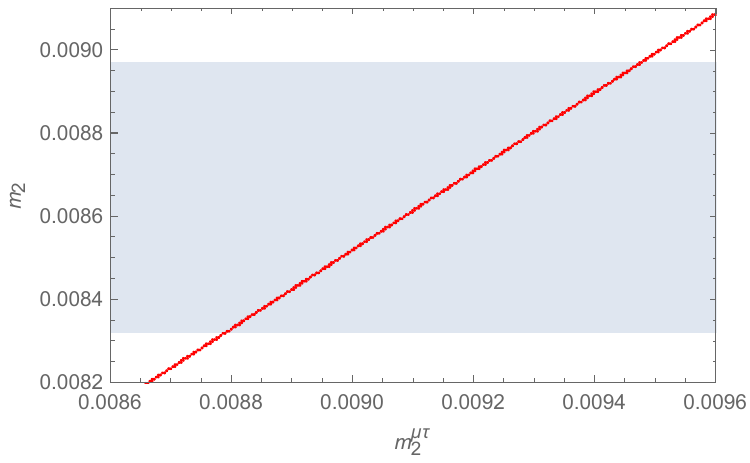}
\hspace{0.02\textwidth}
\includegraphics[width=0.46\textwidth]{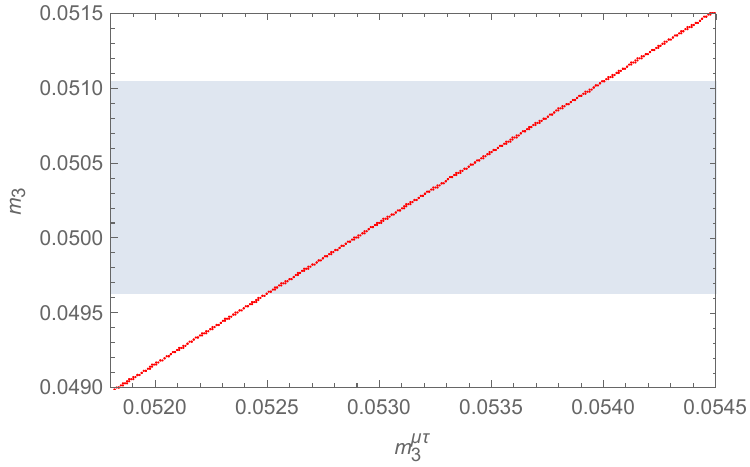}

\vspace{0.1cm}

\makebox[0.46\textwidth]{(a)}
\hspace{0.02\textwidth}
\makebox[0.46\textwidth]{(b)}

\vspace{0.3cm}

\includegraphics[width=0.46\textwidth]{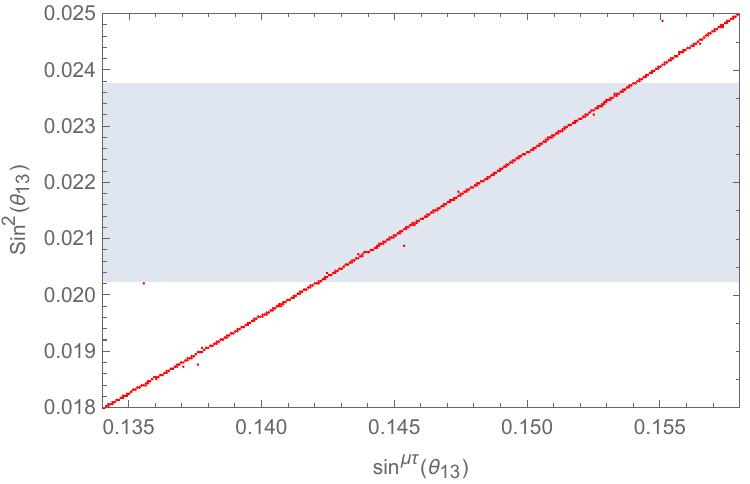}
\hspace{0.02\textwidth}
\includegraphics[width=0.46\textwidth]{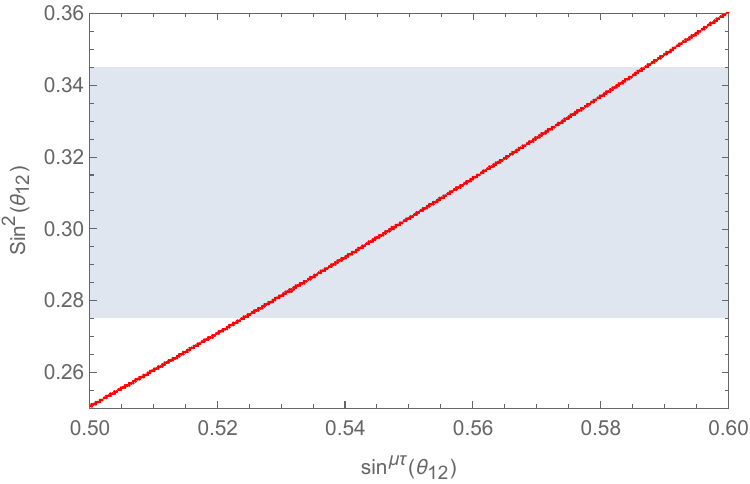}

\vspace{0.1cm}

\makebox[0.46\textwidth]{(c)}
\hspace{0.02\textwidth}
\makebox[0.46\textwidth]{(d)}

\caption{Correlation plots between (a) $m_2$ and $m_2^{\mu\tau}$ (b) $m_3$ and $m_3^{\mu\tau}$, (c) $\sin^2\theta_{13}$ and $\sin^2\theta_{13}^{\mu\tau}$ and (d) $\sin^2\theta_{12}$ and $\sin^2\theta_{12}^{\mu\tau}$ for $\tan\beta=10$ with $\Lambda_s=14\,\mathrm{TeV}$ for the case of NO. The horizontal blue band in each figure represents the $3\sigma$ allowed range of the concerned parameters.}
\end{figure}
\begin{figure}[t]
\centering

\includegraphics[width=0.46\textwidth]{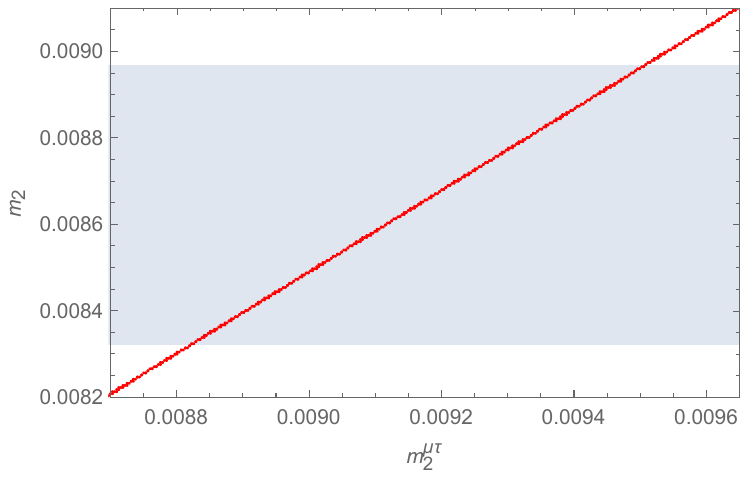}
\hspace{0.02\textwidth}
\includegraphics[width=0.46\textwidth]{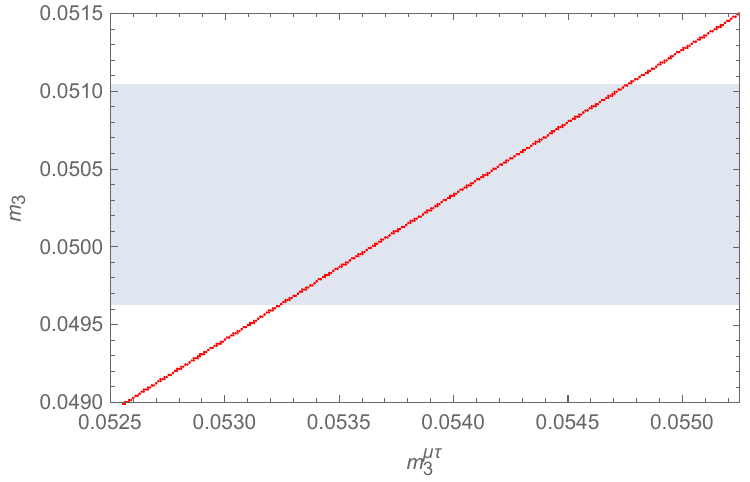}

\vspace{0.1cm}

\makebox[0.46\textwidth]{(a)}
\hspace{0.02\textwidth}
\makebox[0.46\textwidth]{(b)}

\vspace{0.3cm}

\includegraphics[width=0.46\textwidth]{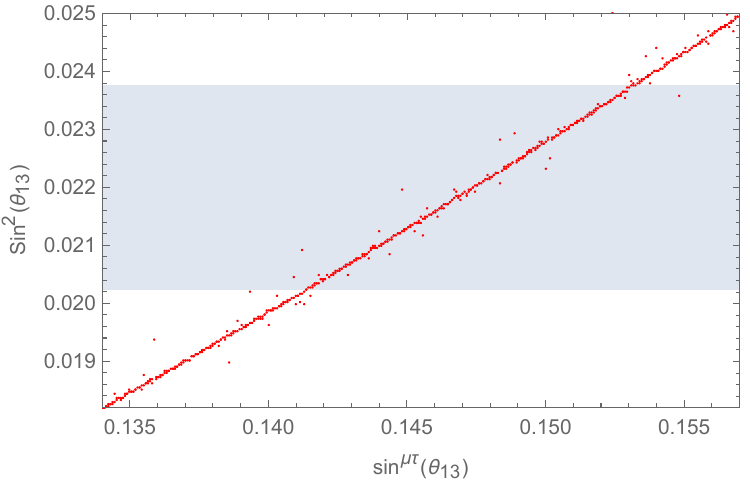}
\hspace{0.02\textwidth}
\includegraphics[width=0.46\textwidth]{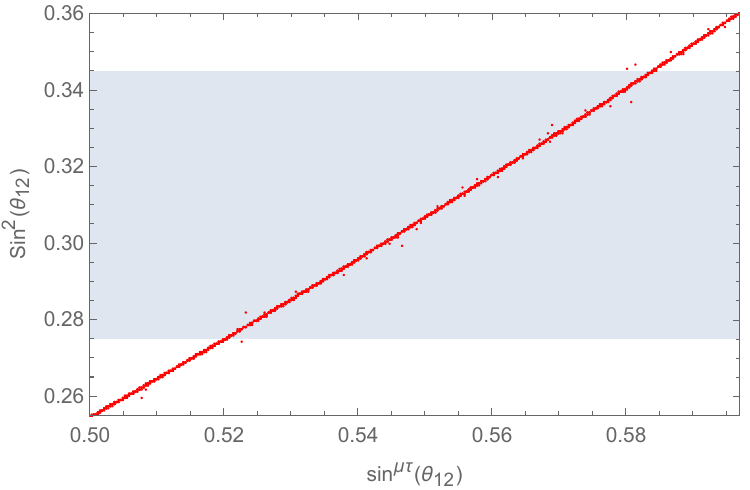}

\vspace{0.1cm}

\makebox[0.46\textwidth]{(c)}
\hspace{0.02\textwidth}
\makebox[0.46\textwidth]{(d)}

\caption{Correlation plots between (a) $m_2$ and $m_2^{\mu\tau}$ (b) $m_3$ and $m_3^{\mu\tau}$, (c) $\sin^2\theta_{13}$ and $\sin^2\theta_{13}^{\mu\tau}$ and (d) $\sin^2\theta_{12}$ and $\sin^2\theta_{12}^{\mu\tau}$ for $\tan\beta=30$ with $\Lambda_s=7\,\mathrm{TeV}$ for the case of NO. The horizontal blue band in each figure represents the $3\sigma$ allowed range of the concerned parameters.}
\end{figure}
\begin{figure}[t]
\centering

\includegraphics[width=0.46\textwidth]{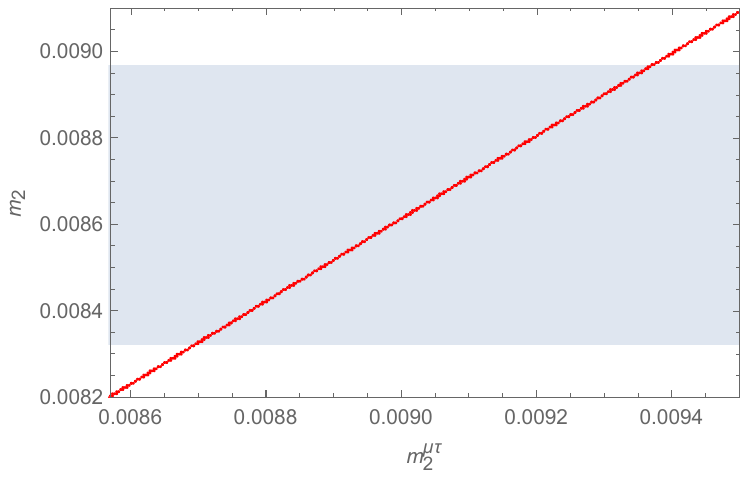}
\hspace{0.02\textwidth}
\includegraphics[width=0.46\textwidth]{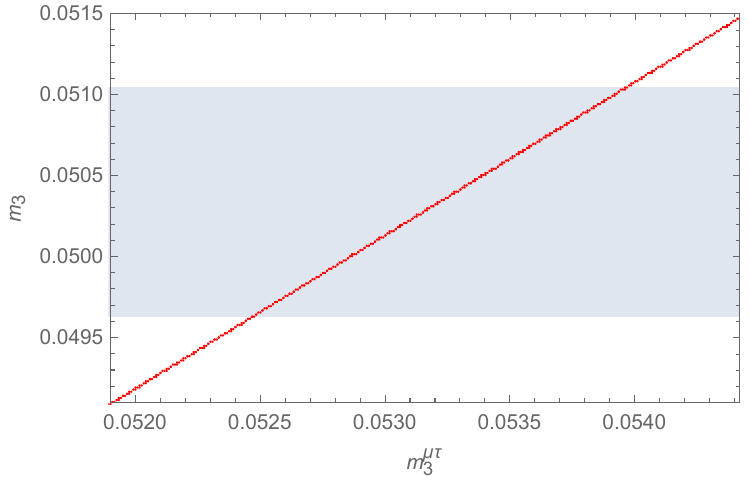}

\vspace{0.1cm}

\makebox[0.46\textwidth]{(a)}
\hspace{0.02\textwidth}
\makebox[0.46\textwidth]{(b)}

\vspace{0.3cm}

\includegraphics[width=0.46\textwidth]{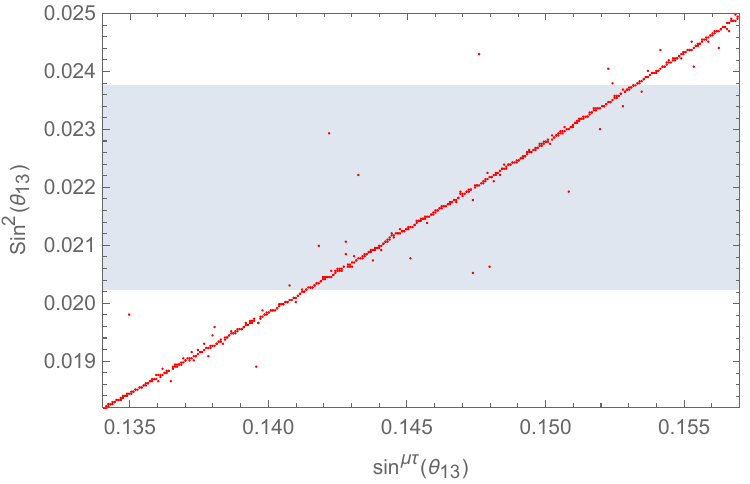}
\hspace{0.02\textwidth}
\includegraphics[width=0.46\textwidth]{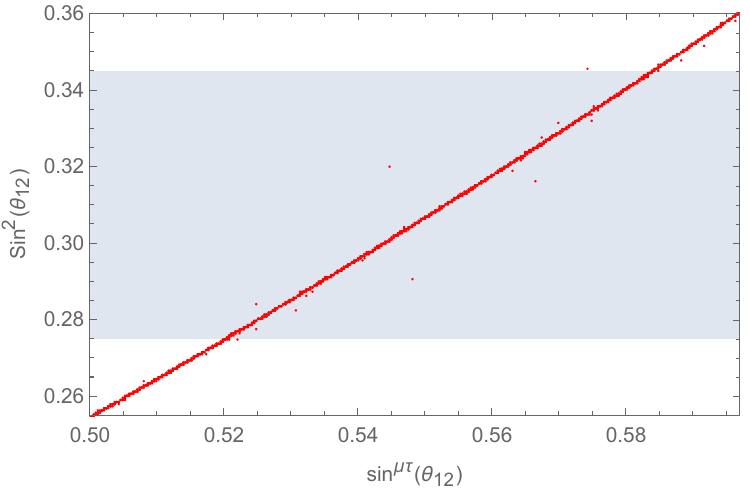}

\vspace{0.1cm}

\makebox[0.46\textwidth]{(c)}
\hspace{0.02\textwidth}
\makebox[0.46\textwidth]{(d)}

\caption{Correlation plots between (a) $m_2$ and $m_2^{\mu\tau}$ (b) $m_3$ and $m_3^{\mu\tau}$, (c) $\sin^2\theta_{13}$ and $\sin^2\theta_{13}^{\mu\tau}$ and (d) $\sin^2\theta_{12}$ and $\sin^2\theta_{12}^{\mu\tau}$ for $\tan\beta=30$ with $\Lambda_s=14\,\mathrm{TeV}$ for the case of NO. The horizontal blue band in each figure represents the $3\sigma$ allowed range of the concerned parameters.}
\end{figure}
\begin{figure}[t]
\centering

\includegraphics[width=0.46\textwidth]{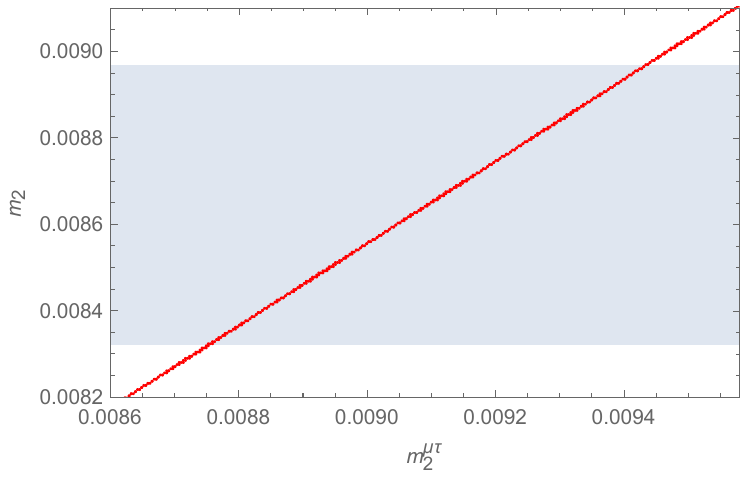}
\hspace{0.02\textwidth}
\includegraphics[width=0.46\textwidth]{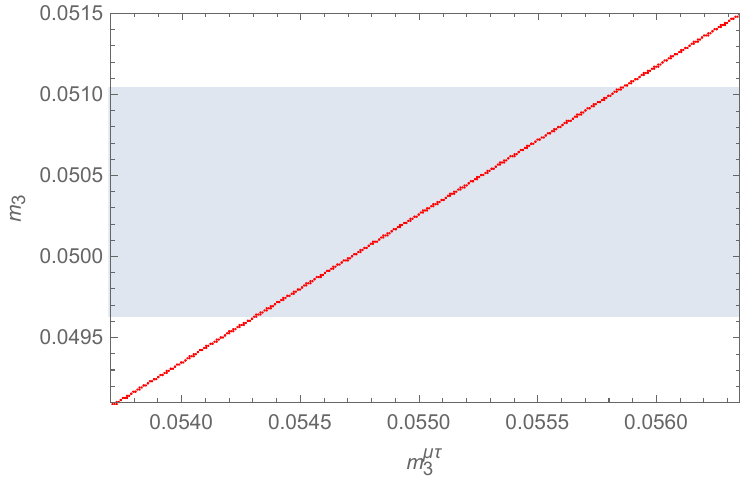}

\vspace{0.1cm}

\makebox[0.46\textwidth]{(a)}
\hspace{0.02\textwidth}
\makebox[0.46\textwidth]{(b)}

\vspace{0.3cm}

\includegraphics[width=0.46\textwidth]{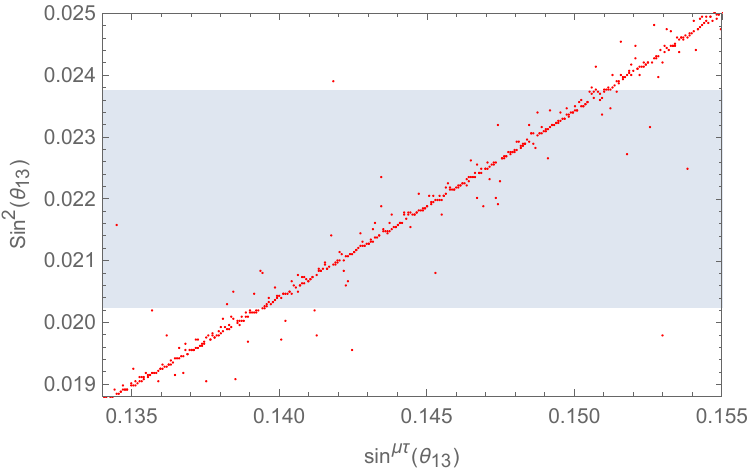}
\hspace{0.02\textwidth}
\includegraphics[width=0.46\textwidth]{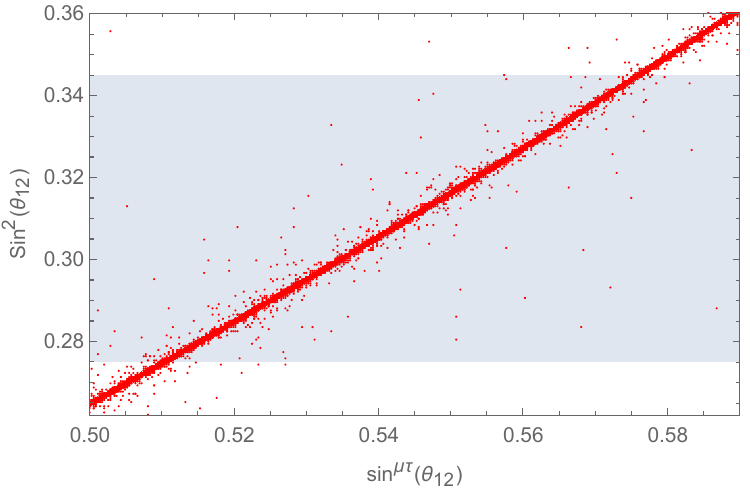}

\vspace{0.1cm}

\makebox[0.46\textwidth]{(c)}
\hspace{0.02\textwidth}
\makebox[0.46\textwidth]{(d)}

\caption{Correlation plots between (a) $m_2$ and $m_2^{\mu\tau}$ (b) $m_3$ and $m_3^{\mu\tau}$, (c) $\sin^2\theta_{13}$ and $\sin^2\theta_{13}^{\mu\tau}$ and (d) $\sin^2\theta_{12}$ and $\sin^2\theta_{12}^{\mu\tau}$ for $\tan\beta=50$ with $\Lambda_s=7\,\mathrm{TeV}$ for the case of NO. The horizontal blue band in each figure represents the $3\sigma$ allowed range of the concerned parameters.}
\end{figure}

\begin{figure}[t]
\centering

\includegraphics[width=0.46\textwidth]{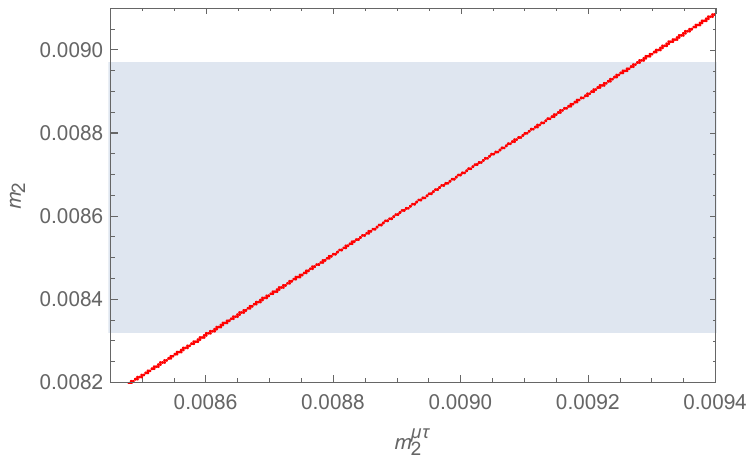}
\hspace{0.02\textwidth}
\includegraphics[width=0.46\textwidth]{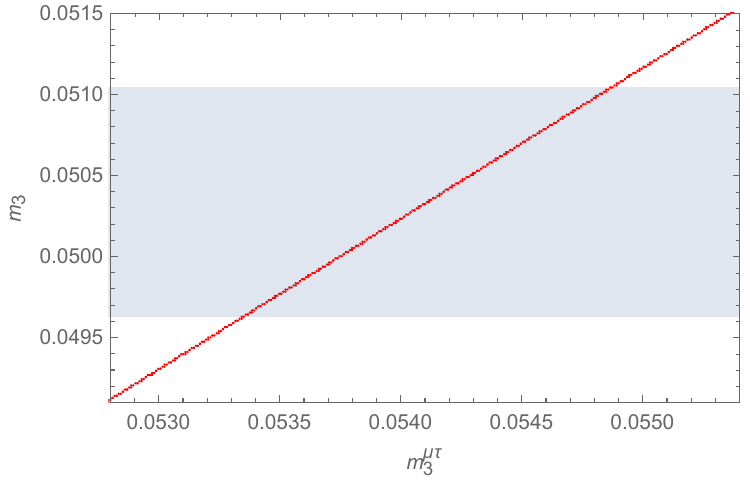}

\vspace{0.1cm}

\makebox[0.46\textwidth]{(a)}
\hspace{0.02\textwidth}
\makebox[0.46\textwidth]{(b)}

\vspace{0.3cm}

\includegraphics[width=0.46\textwidth]{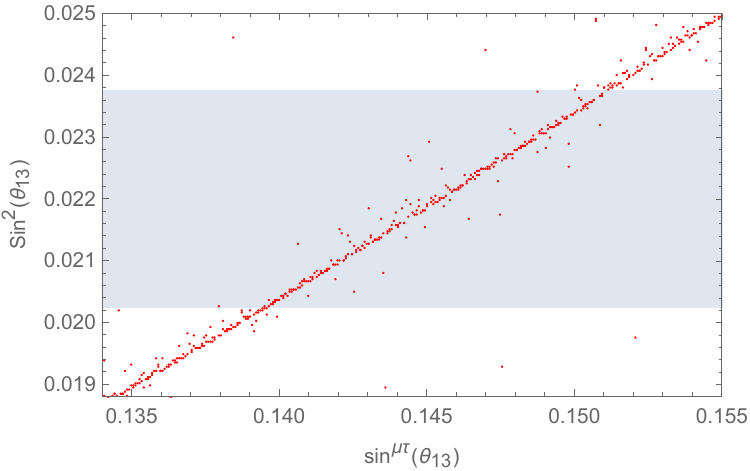}
\hspace{0.02\textwidth}
\includegraphics[width=0.46\textwidth]{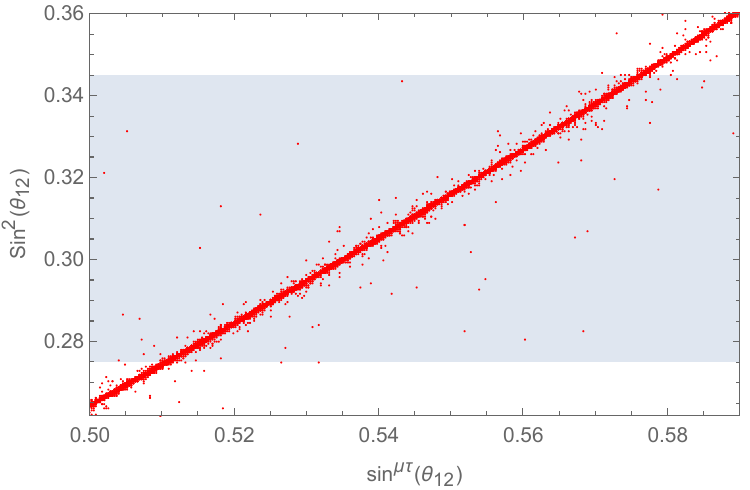}

\vspace{0.1cm}

\makebox[0.46\textwidth]{(c)}
\hspace{0.02\textwidth}
\makebox[0.46\textwidth]{(d)}

\caption{Correlation plots between (a) $m_2$ and $m_2^{\mu\tau}$ (b) $m_3$ and $m_3^{\mu\tau}$, (c) $\sin^2\theta_{13}$ and $\sin^2\theta_{13}^{\mu\tau}$ and (d) $\sin^2\theta_{12}$ and $\sin^2\theta_{12}^{\mu\tau}$ for $\tan\beta=50$ with $\Lambda_s=14\,\mathrm{TeV}$ for the case of NO. The horizontal blue band in each figure represents the $3\sigma$ allowed range of the concerned parameters.}
\end{figure}

\indent~ The numerical analyses for $\tan\beta=30$ and $50$ at $\Lambda_s=7$ and $14~\mathrm{TeV}$ are performed using the same high-energy input values adopted for $\tan\beta=10$ at $\Lambda_s=1~\mathrm{TeV}$. The corresponding results are presented in Tables~5 and 6, respectively. In both cases, the predicted neutrino mass eigenvalues increase with increasing $\Lambda_s$, while the sum of the neutrino masses remains below the cosmological upper bound of $0.12~\mathrm{eV}$. However, the mass-squared differences progressively deviate from their experimentally preferred ranges as $\Lambda_s$ increases. The mixing angles and CP phases exhibit comparatively weaker dependence on $\Lambda_s$ than the mass-squared differences. Overall, the compatibility of the predicted low-energy neutrino parameters with the experimental constraints follows the same trend as observed in the previous analysis.\\
\indent~The above results indicate that high-energy input parameters that provide phenomenologically viable predictions for $\Lambda_s=1~\mathrm{TeV}$ do not necessarily remain viable when $\Lambda_s$ is increased to $7$ or $14~\mathrm{TeV}$. In particular, the predicted mass-squared differences can move outside their allowed $3\sigma$ ranges. We therefore reconsider the high-energy mass eigenvalues $m_2^{\mu\tau}$ and $m_3^{\mu\tau}$ at the larger SUSY-breaking scales while keeping the remaining high-energy input parameters unchanged. For each combination of $\tan\beta$ and $\Lambda_s$, suitable mass inputs are selected from the allowed ranges in Table~3 such that the resulting low-energy mass-squared differences remain compatible with the global-fit constraints. For $\tan\beta=10$ and $\Lambda_s=7~\mathrm{TeV}$, for example, the choice $m_2^{\mu\tau}=0.00856~\mathrm{eV}$ and $m_3^{\mu\tau}=0.05002~\mathrm{eV}$ gives $\Delta m_{21}^2=7.8\times10^{-5}~\mathrm{eV}^2$ and $\Delta m_{31}^2=2.53\times10^{-3}~\mathrm{eV}^2$. When $\Lambda_s$ is increased to $14~\mathrm{TeV}$, these mass inputs no longer yield a consistent value of $\Delta m_{31}^2$. We therefore choose $m_2^{\mu\tau}=0.0080~\mathrm{eV}$ and $m_3^{\mu\tau}=0.049~\mathrm{eV}$, which give $\Delta m_{21}^2=7.1\times10^{-5}~\mathrm{eV}^2$ and $\Delta m_{31}^2=2.45\times10^{-3}~\mathrm{eV}^2$. The corresponding predictions are $\sin^2\theta_{12}=0.31923~(0.31924)$, $\sin^2\theta_{23}=0.50006~(0.50008)$, and $\sin^2\theta_{13}=0.0223~(0.0224)$ for $\Lambda_s=7~(14)~\mathrm{TeV}$, respectively. For Case-I, we obtain $\delta=90.0003^\circ~(90.0004^\circ)$, while for Case-II the corresponding values are $\delta=269.998^\circ~(269.999^\circ)$. A similar procedure is followed for $\tan\beta=30$ and $50$. For $\tan\beta=30$, the high-energy mass inputs $m_2^{\mu\tau}=0.00815~(0.0081)~\mathrm{eV}$ and $m_3^{\mu\tau}=0.0495~(0.048)~\mathrm{eV}$ are adopted for $\Lambda_s=7~(14)~\mathrm{TeV}$. These inputs yield $\Delta m_{21}^2=7.1\times10^{-5}~(7.3\times10^{-5})~\mathrm{eV}^2$ and $\Delta m_{31}^2=2.51\times10^{-3}~(2.56\times10^{-3})~\mathrm{eV}^2$, together with $\sin^2\theta_{12}=0.32374~(0.32377)$, $\sin^2\theta_{23}=0.50007~(0.50008)$, and $\sin^2\theta_{13}=0.0224~(0.0225)$. The corresponding Dirac CP phases are $\delta=90.0003^\circ~(90.0004^\circ)$ for Case-I and $\delta=269.998^\circ~(269.999^\circ)$ for Case-II. For $\tan\beta=50$, we choose $m_2^{\mu\tau}=0.00818~(0.0081)~\mathrm{eV}$ and $m_3^{\mu\tau}=0.0498~(0.0486)~\mathrm{eV}$ for $\Lambda_s=7~(14)~\mathrm{TeV}$. The resulting predictions are $\Delta m_{21}^2=7.0\times10^{-5}~(7.2\times10^{-5})~\mathrm{eV}^2$ and $\Delta m_{31}^2=2.53\times10^{-3}~(2.55\times10^{-3})~\mathrm{eV}^2$, with $\sin^2\theta_{12}=0.3238~(0.3239)$, $\sin^2\theta_{23}=0.50008~(0.50009)$, and $\sin^2\theta_{13}=0.0225~(0.0226)$. For Case-I, $\delta=90.0005^\circ~(90.0006^\circ)$, whereas for Case-II, $\delta=269.997^\circ~(269.999^\circ)$ for $\Lambda_s=7~(14)~\mathrm{TeV}$. 
\clearpage

\begin{table}[t]
\centering
\begin{tabular}{l ccc}
\hline
&& $\tan\beta=10$ \\
\hline
Parameter & $1\ \mathrm{TeV}$& $7\ \mathrm{TeV}$  & $14\ \mathrm{TeV}$  \\
 \hline
$m_2^{\mu\tau}$ & $0-0.010117$ & $0$--$0.009639$ & $0$--$0.009504$\\
$m_3^{\mu\tau}$ & $0-0.057685$& $0$--$0.054844$
& $0$--$0.054035$ \\
$\sin\theta_{13}^{\mu\tau}$ & $0.141604-0.154119$  & $0.14184$--$0.15404$
& $0.14160$--$0.15428$ \\
$\sin\theta_{12}^{\mu\tau}$ & $0.523802-0.586942$ & $0.52314$--$0.58694$
& $0.52248$--$0.58793$ \\
\hline
&&$\tan\beta=30$\\
\hline
$m_2^{\mu\tau}$ &  $0-0.010024$ & $0$--$0.009526$
& $0$--$0.009382$ \\
$m_3^{\mu\tau}$ &  $0-0.057780$ & $0$--$0.054847$
& $0$--$0.054008$\\
$\sin\theta_{13}^{\mu\tau}$ & $0.140842-0.153673$ & $0.14098$--$0.15389$
& $0.14106$--$0.15366$ \\
$\sin\theta_{12}^{\mu\tau}$ & $0.518727-0.584545$ &  $0.51915$--$0.58539$
& $0.51946$--$0.58507$ \\
\hline
&&$\tan\beta=50$\\
\hline
$m_2^{\mu\tau}$ &  $0-0.010055$& $0$--$0.009455$
& $0$--$0.009289$ \\
$m_3^{\mu\tau}$ & $0-0.059788$ & $0$--$0.055899$
& $0$--$0.054932$\\
$\sin\theta_{13}^{\mu\tau}$ &  $0.138748-0.151422$& $0.13879$--$0.15139$
& $0.13894$--$0.15167$ \\
$\sin\theta_{12}^{\mu\tau}$ & $0.507702-0.577650$& $0.50903$--$0.57777$
& $0.50961$--$0.57806$  \\
\hline

\end{tabular}\caption{ Approximate allowed ranges of $m_i^{\mu\tau}$, $\sin\theta_{12}^{\mu\tau}$ and $\sin\theta_{13}^{\mu\tau}$ for $\tan\beta= 10,\ 30$ and $50$  with $\Lambda_s=  1\ TeV$, $7\ TeV$ and $14\ TeV$ for the case of NO.}
\end{table} 
\begin{table}[H]
\centering
\begin{tabular}{lcccc}
\hline
 & High-energy value & \multicolumn{3}{c}{Low-energy value at $\Lambda_{EW}$} \\
\cline{2-5}
\text{Parameter} & $10^{14}\,\mathrm{GeV}$ & $\Lambda_s=1\,\mathrm{TeV}$
& $\Lambda_s=7\,\mathrm{TeV}$ & $\Lambda_s=14\,\mathrm{TeV}$ \\
\hline
$m_1\,(\mathrm{eV})$ & 0 & 0 & 0 & 0 \\
$m_2\,(\mathrm{eV})$ & 0.0096 & 0.008774  & 0.009392 & 0.009616 \\
$m_3\,(\mathrm{eV})$ & 0.0565 & 0.050469 & 0.054025 & 0.055313 \\
$\sin^2\theta_{13}$ & 0.0222 & 0.02223 & 0.02235 & 0.02236 \\
$\sin^2\theta_{23}$ & 0.5 & 0.50003 & 0.50007 & 0.50008\\
$\sin^2\theta_{12}$ & 0.3025 & 0.30253 & 0.31364 & 0.31365 \\
$\Delta m_{21}^2\,(10^{-5}\,\mathrm{eV}^2)$
& -- & 7.70 & 8.82 & 9.25 \\
$\Delta m_{31}^2\,(10^{-3}\,\mathrm{eV}^2)$
& -- & 2.55 & 2.91 & 3.05 \\
$\sum_i m_i\,(\mathrm{eV})$
& -- & 0.059244 & 0.063417 & 0.064929 \\
\hline
\multicolumn{5}{c}{\text{Case-I}} \\
\hline
$\delta\,(^\circ)$ & 90 & 90.0002 & 90.0003 & 90.0004 \\
$\sigma\,(^\circ)$ & 270 & 269.9997  & 269.9995 & 269.9994 \\
$\phi_1\,(^\circ)$ & 90 & 90.0001 & 90.0002 & 90.0003 \\
$\phi_2\,(^\circ)$ & 0 & 0 & 0 & 0 \\
$\phi_3\,(^\circ)$ & 0 & 0 & 0 & 0 \\
$J$ & -- & 0.0331 & 0.03311 & 0.03312 \\
$|\langle m\rangle_{ee}|\,(\mathrm{eV})$
& -- & 0.003717 & 0.004086 & 0.004183 \\
\hline
\multicolumn{5}{c}{\text{Case-II}} \\
\hline
$\delta\,(^\circ)$ & 270 & 269.9998 & 269.9997 & 269.9996 \\
$\sigma\,(^\circ)$ & 90 & 90.0001 & 90.0003 & 90.0004 \\
$\phi_1\,(^\circ)$ & 270 & 269.9996 & 269.9995 & 269.9995 \\
$\phi_2\,(^\circ)$ & 0 & 0 & 0 & 0 \\
$\phi_3\,(^\circ)$ & 0 & 0 & 0 & 0 \\
$J$ & --  &- 0.0331 & -0.03311 &- 0.03312 \\
$|\langle m\rangle_{ee}|\,(\mathrm{eV})$
& -- & 0.003717 & 0.004086 & 0.004183  \\
\hline
\end{tabular}
\caption{High-energy input values at $\Lambda_{\mu\tau}=10^{14}\,\mathrm{GeV}$ and the corresponding low-energy values at $\Lambda_{EW}$ for $\tan\beta=10$ and $\Lambda_s=1\ TeV$, $7\ TeV$, and $14~\mathrm{TeV}$ in the NO scenario.}
\label{tab:NO_tanbeta10}
\end{table}

\begin{table}[H]
\centering
\begin{tabular}{lcccc}
\hline
 & High-energy value & \multicolumn{3}{c}{Low-energy value at $\Lambda_{EW}$} \\
\cline{2-5}
\text{Parameter} & $10^{14}\,\mathrm{GeV}$ & $\Lambda_s=1\,\mathrm{TeV}$
& $\Lambda_s=7\,\mathrm{TeV}$ & $\Lambda_s=14\,\mathrm{TeV}$ \\
\hline
$m_1\,(\mathrm{eV})$ & 0 & 0 & 0 & 0 \\
$m_2\,(\mathrm{eV})$ & 0.0096 &  0.008599 & 0.009394 & 0.009619 \\
$m_3\,(\mathrm{eV})$ & 0.0565 & 0.050243 & 0.054055 & 0.055359 \\
$\sin^2\theta_{13}$ & 0.0222 & 0.022420 & 0.02237 & 0.02239 \\
$\sin^2\theta_{23}$ & 0.5 & 0.50029 & 0.5006 & 0.5008\\
$\sin^2\theta_{12}$ & 0.3025 & 0.302730 & 0.31369 & 0.31375 \\
$\Delta m_{21}^2\,(10^{-5}\,\mathrm{eV}^2)$
& -- & 7.39 & 8.83 & 9.26 \\
$\Delta m_{31}^2\,(10^{-3}\,\mathrm{eV}^2)$
& -- & 2.52 & 2.92 & 3.06 \\
$\sum_i m_i\,(\mathrm{eV})$
& -- & 0.058842 & 0.063449 & 0.064978 \\
\hline
\multicolumn{5}{c}{\text{Case-I}} \\
\hline
$\delta\,(^\circ)$ & 90 & 90.002 & 90.003 & 90.004 \\
$\sigma\,(^\circ)$ & 270 & 269.998 & 269.996 & 269.995 \\
$\phi_1\,(^\circ)$ & 90 & 90.001 & 90.002 & 90.003 \\
$\phi_2\,(^\circ)$ & 0 & 0 & 0 & 0 \\
$\phi_3\,(^\circ)$ & 0 & 0 & 0 & 0 \\
$J$ & -- & 0.03320 & 0.03321 & 0.03326 \\
$|\langle m\rangle_{ee}|\,(\mathrm{eV})$
& -- & 0.00374 & 0.004078 & 0.004734 \\
\hline
\multicolumn{5}{c}{\text{Case-II}} \\
\hline
$\delta\,(^\circ)$ & 270 & 269.9998  & 269.9996 & 269.9985 \\
$\sigma\,(^\circ)$ & 90 & 90.002 & 90.003 & 90.004 \\
$\phi_1\,(^\circ)$ & 270 & 269.9999 & 269.9998 & 269.9997 \\
$\phi_2\,(^\circ)$ & 0 & 0 & 0 & 0 \\
$\phi_3\,(^\circ)$ & 0 & 0 & 0 & 0 \\
$J$ & --  & -0.03320 &- 0.03321 &- 0.03326 \\
$|\langle m\rangle_{ee}|\,(\mathrm{eV})$
& -- & 0.00374 & 0.004078 & 0.004734 \\
\hline
\end{tabular}
\caption{High-energy input values at $\Lambda_{\mu\tau}=10^{14}\,\mathrm{GeV}$ and the corresponding low-energy values at $\Lambda_{EW}$ for $\tan\beta=30$ and $\Lambda_s=1\ TeV$, $7\ TeV$, and $14~\mathrm{TeV}$ in the NO scenario.}
\label{tab:NO_tanbeta30}
\end{table}

\begin{table}[H]
\centering
\begin{tabular}{lcccc}
\hline
 & High-energy value & \multicolumn{3}{c}{Low-energy value at $\Lambda_{EW}$} \\
\cline{2-5}
\text{Parameter} & $10^{14}\,\mathrm{GeV}$ & $\Lambda_s=1\,\mathrm{TeV}$
& $\Lambda_s=7\,\mathrm{TeV}$ & $\Lambda_s=14\,\mathrm{TeV}$ \\
\hline
$m_1\,(\mathrm{eV})$ & 0 & 0 & 0 & 0 \\
$m_2\,(\mathrm{eV})$ & 0.0096 & 0.008394 & 0.009410 & 0.009640\\
$m_3\,(\mathrm{eV})$ & 0.0565 & 0.049967 & 0.054196 & 0.055533  \\
$\sin^2\theta_{13}$ & 0.0222 & 0.023210 & 0.02246 & 0.02248 \\
$\sin^2\theta_{23}$ & 0.5 & 0.50081 & 0.50166 & 0.50198 \\
$\sin^2\theta_{12}$ & 0.3025 & 0.306780 & 0.31396 & 0.31402 \\
$\Delta m_{21}^2\,(10^{-5}\,\mathrm{eV}^2)$
& -- & 7.05 & 8.89 & 9.29 \\
$\Delta m_{31}^2\,(10^{-3}\,\mathrm{eV}^2)$
& -- & 2.49 & 2.94 & 3.08 \\
$\sum_i m_i\,(\mathrm{eV})$
& -- & 0.05507 & 0.063606 & 0.065173 \\
\hline
\multicolumn{5}{c}{\text{Case-I}} \\
\hline
$\delta\,(^\circ)$ & 90 & 90.004 & 90.008 & 90.010 \\
$\sigma\,(^\circ)$ & 270 & 269.998 & 269.996 & 269.995 \\
$\phi_1\,(^\circ)$ & 90 & 90.003 & 90.007 & 90.008 \\
$\phi_2\,(^\circ)$ & 0 & 0 & 0 & 0 \\
$\phi_3\,(^\circ)$ & 0 & 0 & 0 & 0 \\
$J$ & -- & 0.0333 & 0.03331 & 0.03332 \\
$|\langle m\rangle_{ee}|\,(\mathrm{eV})$
& -- & 0.00389 & 0.004066 & 0.004159  \\
\hline
\multicolumn{5}{c}{\text{Case-II}} \\
\hline
$\delta\,(^\circ)$ & 270 & 269.998 & 269.997 & 269.996 \\
$\sigma\,(^\circ)$ & 90 & 90.004 & 90.006 & 90.087 \\
$\phi_1\,(^\circ)$ & 270 & 269.999 & 269.998 & 269.997 \\
$\phi_2\,(^\circ)$ & 0 & 0 & 0 & 0 \\
$\phi_3\,(^\circ)$ & 0 & 0 & 0 & 0 \\
$J$ & --  & -0.0333 & -0.03331 & -0.03332 \\
$|\langle m\rangle_{ee}|\,(\mathrm{eV})$
& -- & 0.00389 & 0.004066 & 0.004159 \\
\hline
\end{tabular}
\caption{High-energy input values at $\Lambda_{\mu\tau}=10^{14}\,\mathrm{GeV}$ and the corresponding low-energy values at $\Lambda_{EW}$ for $\tan\beta=50$ and $\Lambda_s=1\ TeV$, $7\ TeV$, and $14~\mathrm{TeV}$ in the NO scenario.}
\label{tab:NO_tanbeta50}
\end{table}

\subsection{Inverted Order}
We next consider the IO scenario, following a procedure analogous to that adopted for the NO case. In the minimal seesaw framework, IO is characterized by a vanishing lightest neutrino mass, $m_3^{\mu\tau}=0$, with the remaining mass eigenvalues satisfying $m_2^{\mu\tau}>m_1^{\mu\tau}$. The high-energy input values of $m_1^{\mu\tau}$, $m_2^{\mu\tau}$, $\theta_{12}^{\mu\tau}$, and $\theta_{13}^{\mu\tau}$ are determined from the corresponding correlation analyses. The correlation plots for $\Lambda_s=7$, and $14~\mathrm{TeV}$ and for $\tan\beta=10$, $30$, and $50$ are presented in Figs.~7(a)-(d), 8(a)-(d), 9(a)-(d), 10(a)-(d), 11(a)-(d) and 12(a)-(d). The approximate allowed ranges extracted from these correlations are presented in Table~7. As in the NO case, $\mu$--$\tau$ reflection symmetry is imposed at the high-energy scale $\Lambda_{\mu\tau}=10^{14}~\mathrm{GeV}$. Accordingly, $\theta_{23}^{\mu\tau}$ and the CP phases are fixed according to the symmetry conditions given in the corresponding Eqs.(\ref{eq:C})-(\ref{eq:D}). Using the selected high-energy input parameters in the relevant analytical expressions, we obtain the corresponding low-energy neutrino parameters at $\Lambda_{\rm EW}$. The analysis is performed for $\tan\beta=10$, $30$, and $50$ and for $\Lambda_s=1\ TeV$, $7\ TeV$, and $14~\mathrm{TeV}$.\\
\indent~ For $\tan\beta=10$, the low-energy predictions obtained for the three values of $\Lambda_s$ are presented in Table~8. The results demonstrate the variation of the predicted low-energy observables with the SUSY-breaking scale. The selected high-energy inputs provide mass-squared differences compatible with the experimental constraints for $\Lambda_s=1~\mathrm{TeV}$. However, when $\Lambda_s$ is increased to $7$ and $14~\mathrm{TeV}$, the same high-energy inputs yield $\Delta m_{21}^2=11.78\times10^{-5}~(12.36\times10^{-5})~\mathrm{eV}^2$ and $\Delta m_{31}^2=3.07\times10^{-3}~(3.21\times10^{-3})~\mathrm{eV}^2$, respectively, indicating that the corresponding parameter set no longer remains compatible with the global-fit constraints. This demonstrates the sensitivity of the allowed high-energy parameter space to the SUSY-breaking scale. The mixing angles $\sin^2\theta_12$ and $\sin^2\theta_13$ also increase with increasing $\Lambda_s$. In contrast, the variation in $\sin^2\theta_{23}$ is comparatively small. We obtain $\sin^2\theta_{23}=0.49999$, $0.49991$, and $0.49989$ for $\Lambda_s=1$, $7$, and $14~\mathrm{TeV}$, respectively. Since $\mu$--$\tau$ reflection symmetry imposes $\sin^2\theta_{23}^{\mu\tau}=0.5$ at the high-energy scale, radiative corrections slightly lower its value at the low-energy scale, placing $\theta_{23}$ in the first octant. This behavior is opposite to that obtained in the NO scenario, where the corresponding radiative shift is towards values above $0.5$. The low-energy CP phases also depend on the SUSY-breaking scale. For Case-I, the predicted values of $\delta$ decrease as $\Lambda_s$ increases. For Case-II, the corresponding values increase with $\Lambda_s$. The Jarlskog invariant $J$ and the effective Majorana mass $|\langle m\rangle_{ee}|$ likewise acquire small radiative corrections. Their dependence on $\Lambda_s$ follows the same general pattern as that found in the NO scenario.\\
\begin{figure}[t]
\centering

\includegraphics[width=0.46\textwidth]{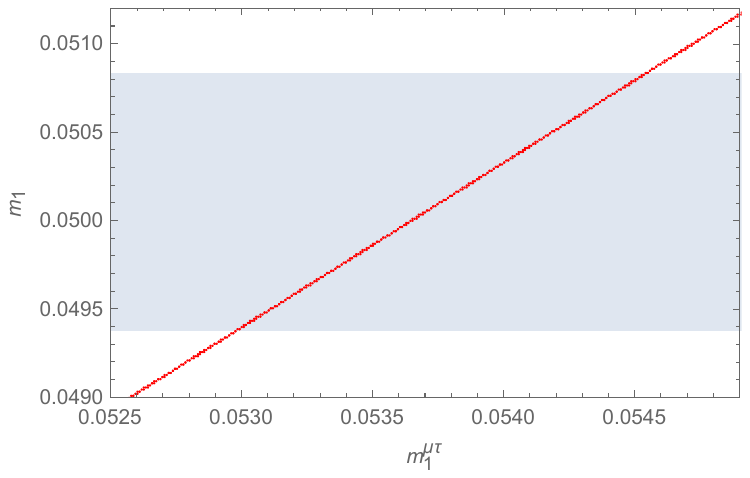}
\hspace{0.02\textwidth}
\includegraphics[width=0.46\textwidth]{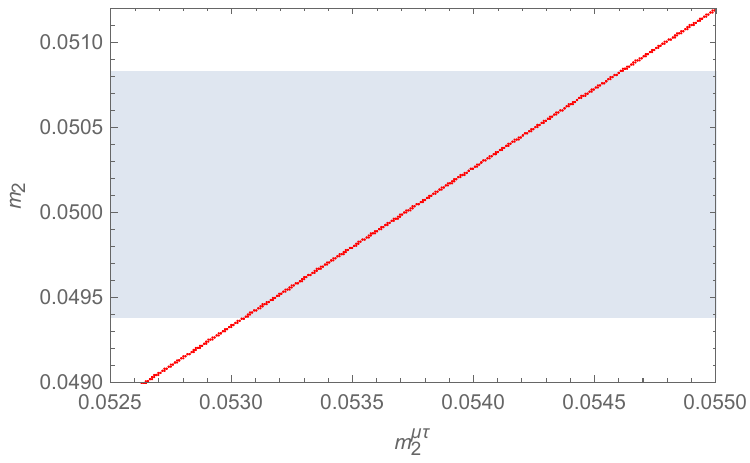}

\vspace{0.1cm}

\makebox[0.46\textwidth]{(a)}
\hspace{0.02\textwidth}
\makebox[0.46\textwidth]{(b)}

\vspace{0.3cm}

\includegraphics[width=0.46\textwidth]{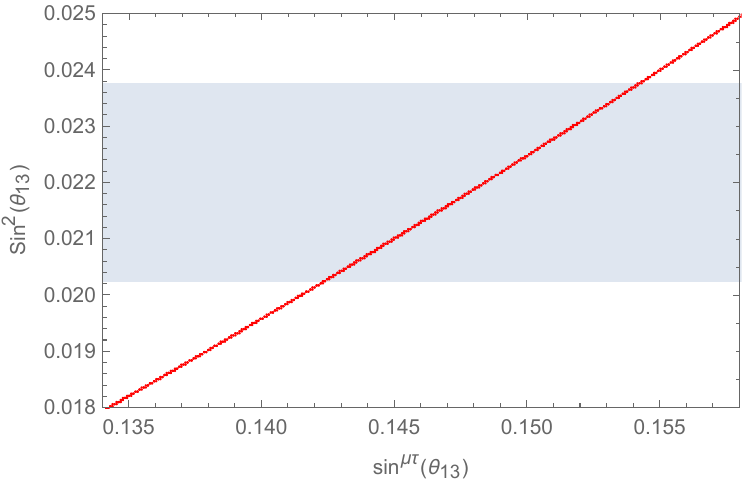}
\hspace{0.02\textwidth}
\includegraphics[width=0.46\textwidth]{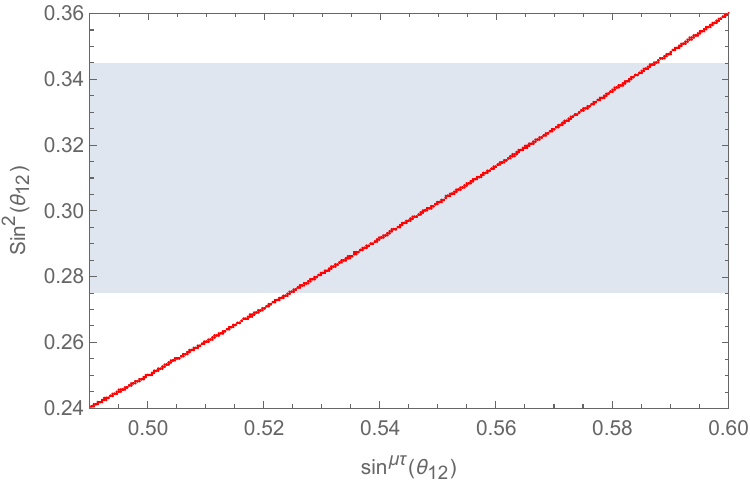}

\vspace{0.1cm}

\makebox[0.46\textwidth]{(c)}
\hspace{0.02\textwidth}
\makebox[0.46\textwidth]{(d)}

\caption{Correlation plots between (a) $m_1$ and $m_1^{\mu\tau}$ (b) $m_2$ and $m_2^{\mu\tau}$, (c) $\sin^2\theta_{13}$ and $\sin^2\theta_{13}^{\mu\tau}$ and (d) $\sin^2\theta_{12}$ and $\sin^2\theta_{12}^{\mu\tau}$ for $\tan\beta=10$ with $\Lambda_s=7\,\mathrm{TeV}$ for the case of IO. The horizontal blue band in each figure represents the $3\sigma$ allowed range of the concerned parameters.}
\end{figure}
\begin{figure}[t]
\centering

\includegraphics[width=0.46\textwidth]{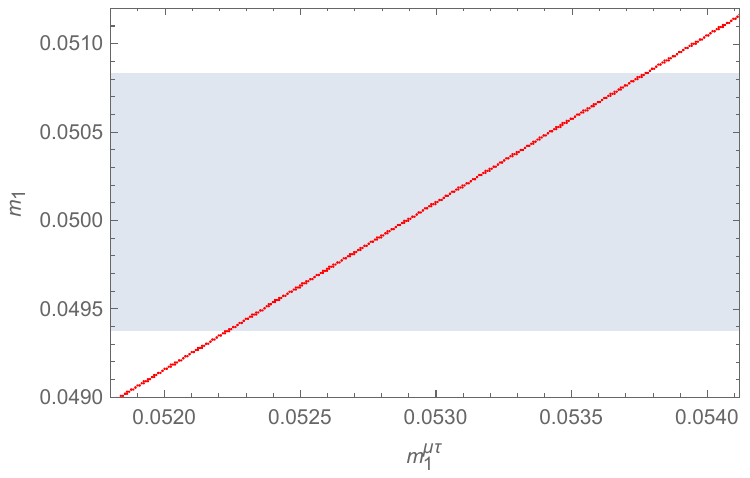}
\hspace{0.02\textwidth}
\includegraphics[width=0.46\textwidth]{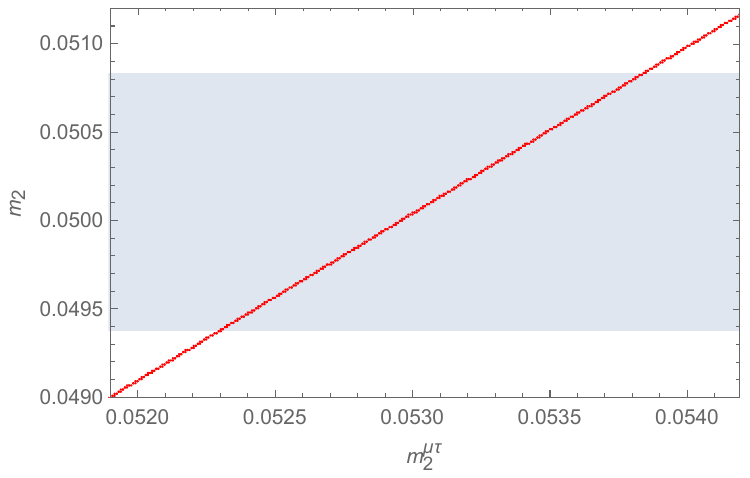}

\vspace{0.1cm}

\makebox[0.46\textwidth]{(a)}
\hspace{0.02\textwidth}
\makebox[0.46\textwidth]{(b)}

\vspace{0.3cm}

\includegraphics[width=0.46\textwidth]{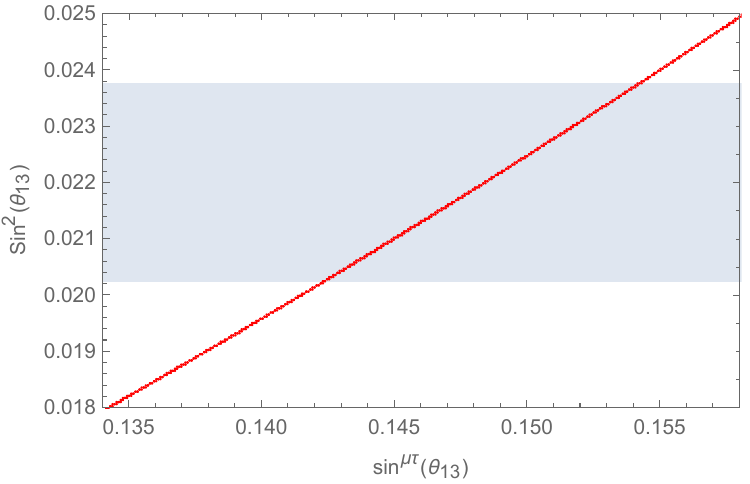}
\hspace{0.02\textwidth}
\includegraphics[width=0.46\textwidth]{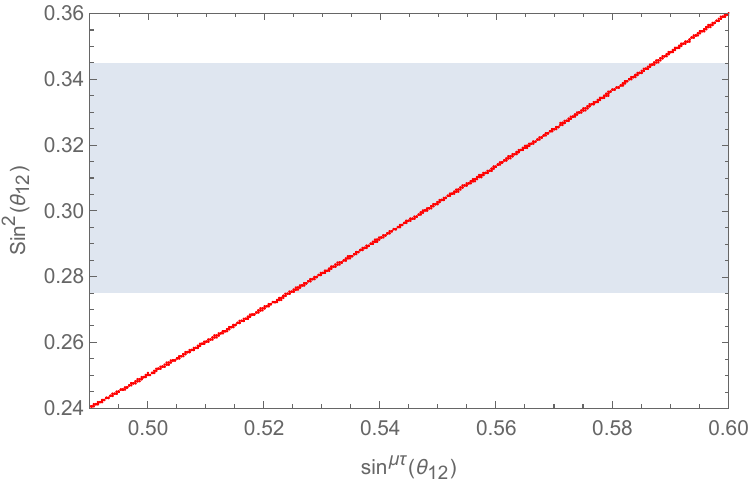}

\vspace{0.1cm}

\makebox[0.46\textwidth]{(c)}
\hspace{0.02\textwidth}
\makebox[0.46\textwidth]{(d)}

\caption{Correlation plots between (a) $m_1$ and $m_1^{\mu\tau}$ (b) $m_2$ and $m_2^{\mu\tau}$, (c) $\sin^2\theta_{13}$ and $\sin^2\theta_{13}^{\mu\tau}$ and (d) $\sin^2\theta_{12}$ and $\sin^2\theta_{12}^{\mu\tau}$ for $\tan\beta=10$ with $\Lambda_s=14\,\mathrm{TeV}$ for the case of IO. The horizontal blue band in each figure represents the $3\sigma$ allowed range of the concerned parameters.}
\end{figure}
\begin{figure}[t]
\centering

\includegraphics[width=0.46\textwidth]{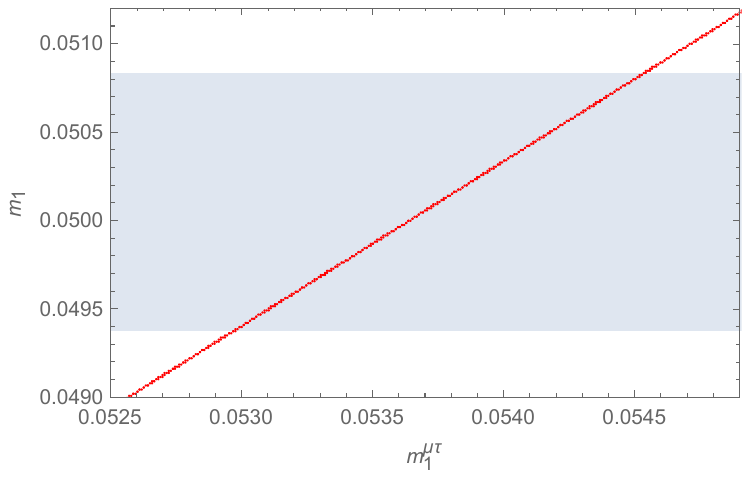}
\hspace{0.02\textwidth}
\includegraphics[width=0.46\textwidth]{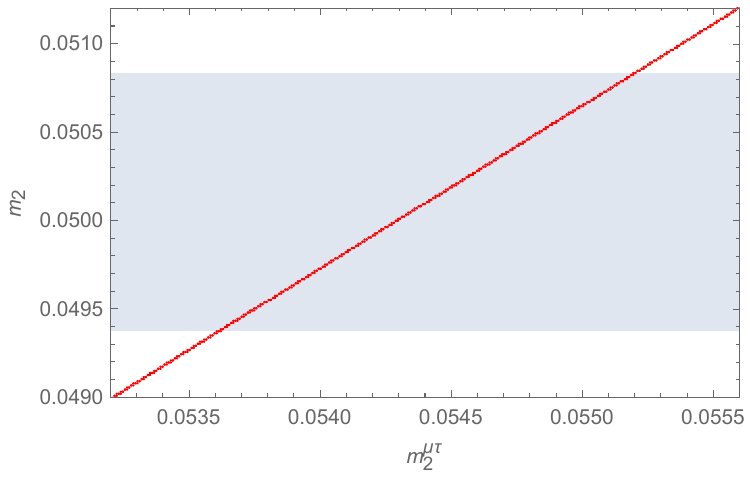}

\vspace{0.1cm}

\makebox[0.46\textwidth]{(a)}
\hspace{0.02\textwidth}
\makebox[0.46\textwidth]{(b)}

\vspace{0.3cm}

\includegraphics[width=0.46\textwidth]{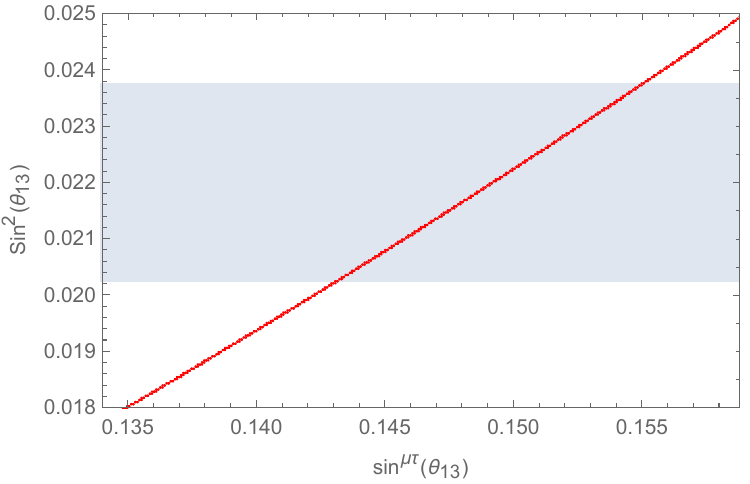}
\hspace{0.02\textwidth}
\includegraphics[width=0.46\textwidth]{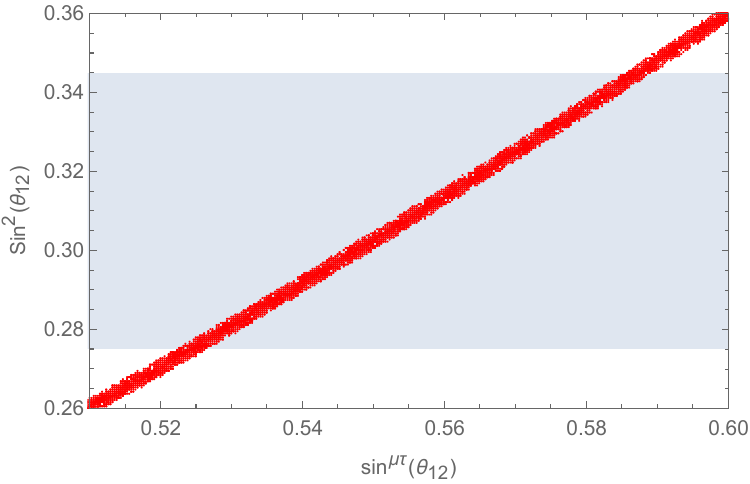}

\vspace{0.1cm}

\makebox[0.46\textwidth]{(c)}
\hspace{0.02\textwidth}
\makebox[0.46\textwidth]{(d)}

\caption{Correlation plots between (a) $m_1$ and $m_1^{\mu\tau}$ (b) $m_2$ and $m_2^{\mu\tau}$, (c) $\sin^2\theta_{13}$ and $\sin^2\theta_{13}^{\mu\tau}$ and (d) $\sin^2\theta_{12}$ and $\sin^2\theta_{12}^{\mu\tau}$ for $\tan\beta=30$ with $\Lambda_s=7\,\mathrm{TeV}$ for the case of IO. The horizontal blue band in each figure represents the $3\sigma$ allowed range of the concerned parameters.}
\end{figure}
\begin{figure}[t]
\centering

\includegraphics[width=0.46\textwidth]{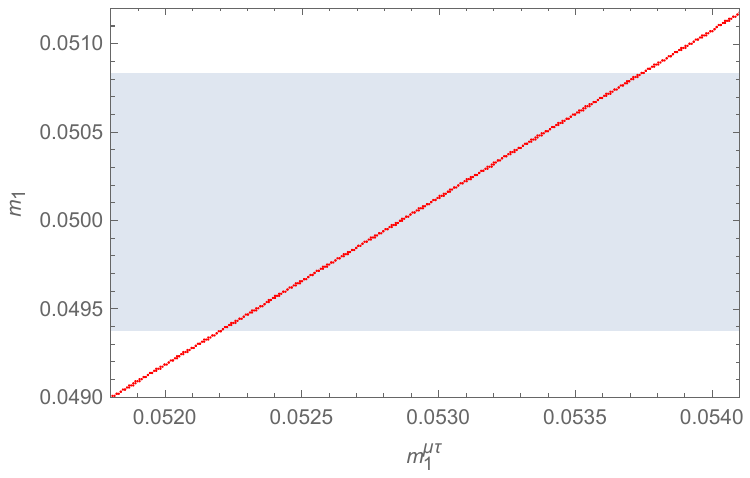}
\hspace{0.02\textwidth}
\includegraphics[width=0.46\textwidth]{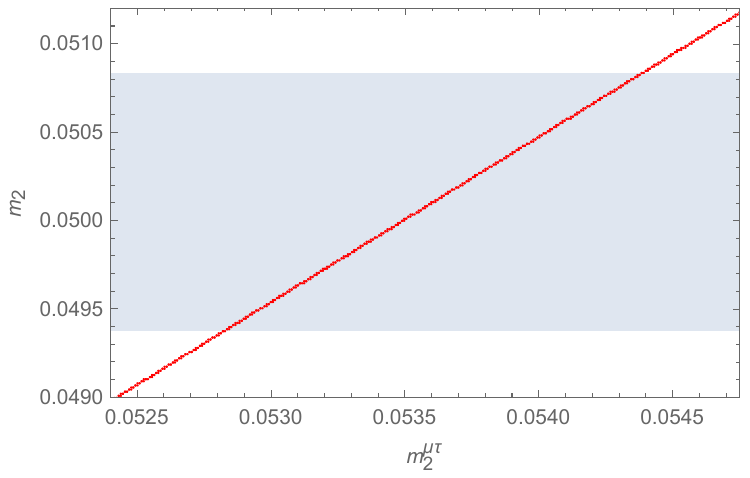}

\vspace{0.1cm}

\makebox[0.46\textwidth]{(a)}
\hspace{0.02\textwidth}
\makebox[0.46\textwidth]{(b)}

\vspace{0.3cm}

\includegraphics[width=0.46\textwidth]{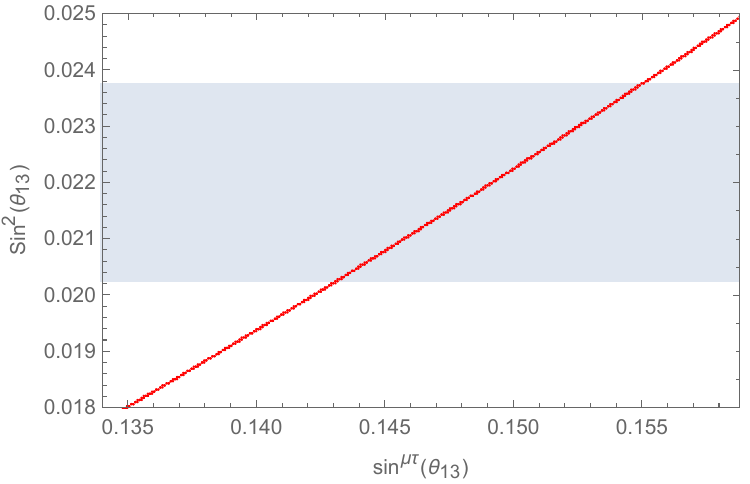}
\hspace{0.02\textwidth}
\includegraphics[width=0.46\textwidth]{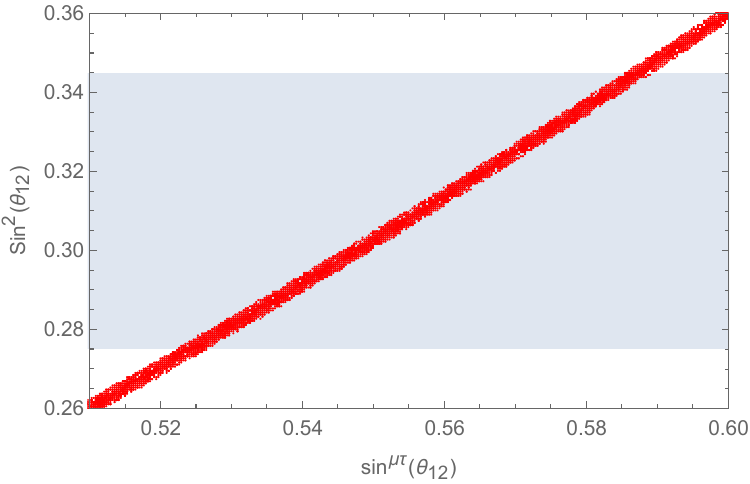}

\vspace{0.1cm}

\makebox[0.46\textwidth]{(c)}
\hspace{0.02\textwidth}
\makebox[0.46\textwidth]{(d)}

\caption{Correlation plots between (a) $m_1$ and $m_1^{\mu\tau}$ (b) $m_2$ and $m_2^{\mu\tau}$, (c) $\sin^2\theta_{13}$ and $\sin^2\theta_{13}^{\mu\tau}$ and (d) $\sin^2\theta_{12}$ and $\sin^2\theta_{12}^{\mu\tau}$ for $\tan\beta=30$ with $\Lambda_s=14\,\mathrm{TeV}$ for the case of IO. The horizontal blue band in each figure represents the $3\sigma$ allowed range of the concerned parameters.}
\end{figure}
\begin{figure}[t]
\centering

\includegraphics[width=0.46\textwidth]{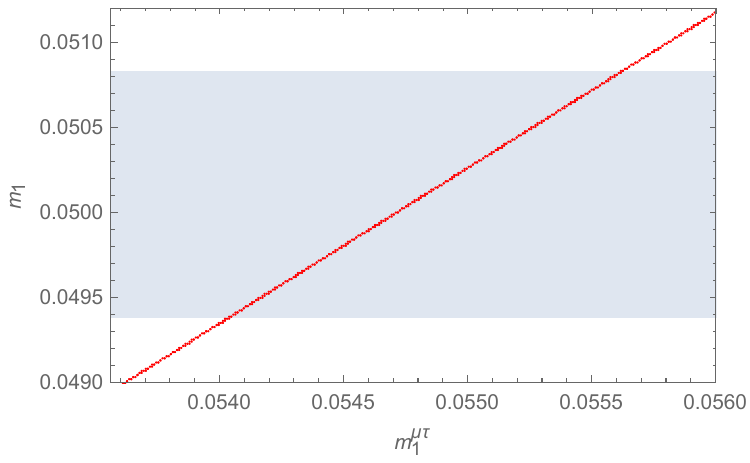}
\hspace{0.02\textwidth}
\includegraphics[width=0.46\textwidth]{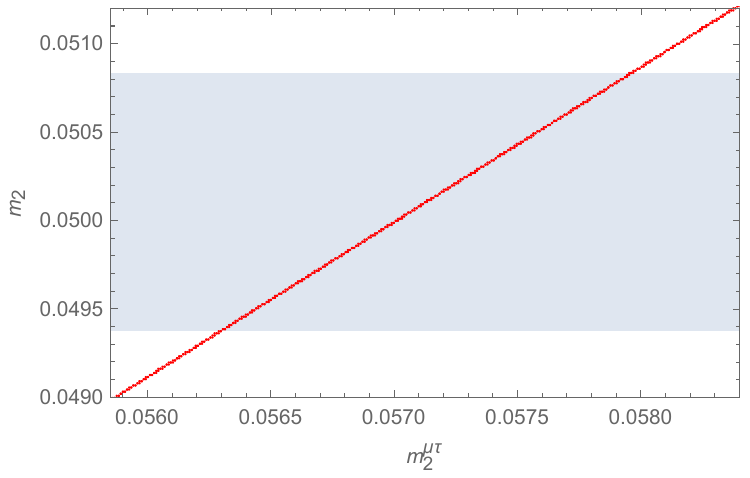}

\vspace{0.1cm}

\makebox[0.46\textwidth]{(a)}
\hspace{0.02\textwidth}
\makebox[0.46\textwidth]{(b)}

\vspace{0.3cm}

\includegraphics[width=0.46\textwidth]{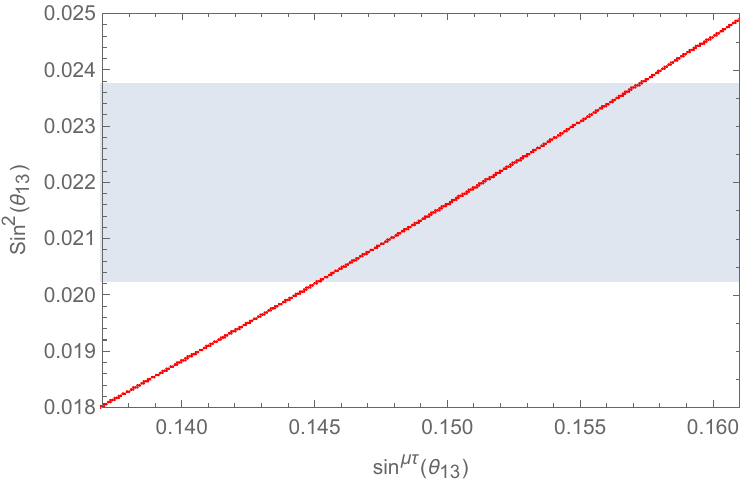}
\hspace{0.02\textwidth}
\includegraphics[width=0.46\textwidth]{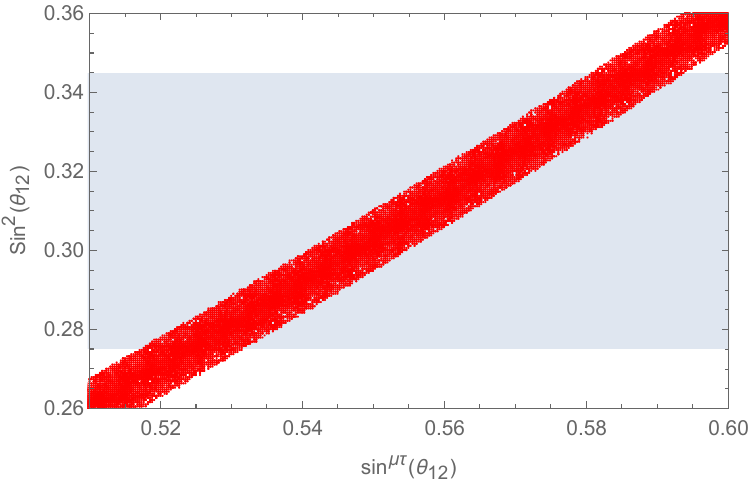}

\vspace{0.1cm}

\makebox[0.46\textwidth]{(c)}
\hspace{0.02\textwidth}
\makebox[0.46\textwidth]{(d)}

\caption{Correlation plots between (a) $m_1$ and $m_1^{\mu\tau}$ (b) $m_2$ and $m_2^{\mu\tau}$, (c) $\sin^2\theta_{13}$ and $\sin^2\theta_{13}^{\mu\tau}$ and (d) $\sin^2\theta_{12}$ and $\sin^2\theta_{12}^{\mu\tau}$ for $\tan\beta=50$ with $\Lambda_s=7\,\mathrm{TeV}$ for the case of IO. The horizontal blue band in each figure represents the $3\sigma$ allowed range of the concerned parameters.}
\end{figure}
\begin{figure}[t]
\centering

\includegraphics[width=0.46\textwidth]{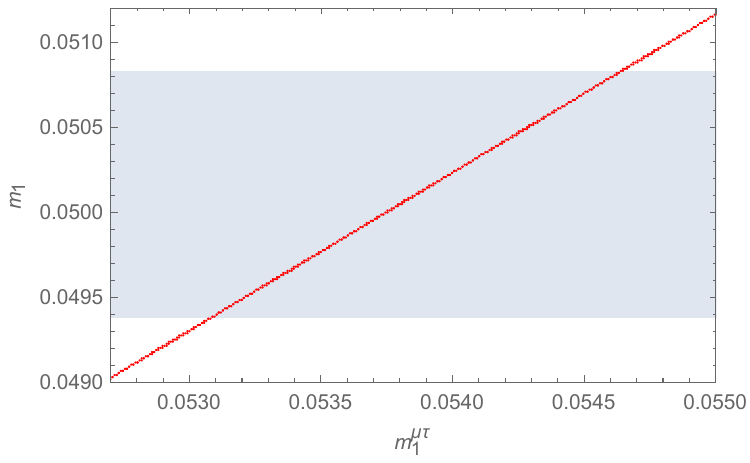}
\hspace{0.02\textwidth}
\includegraphics[width=0.46\textwidth]{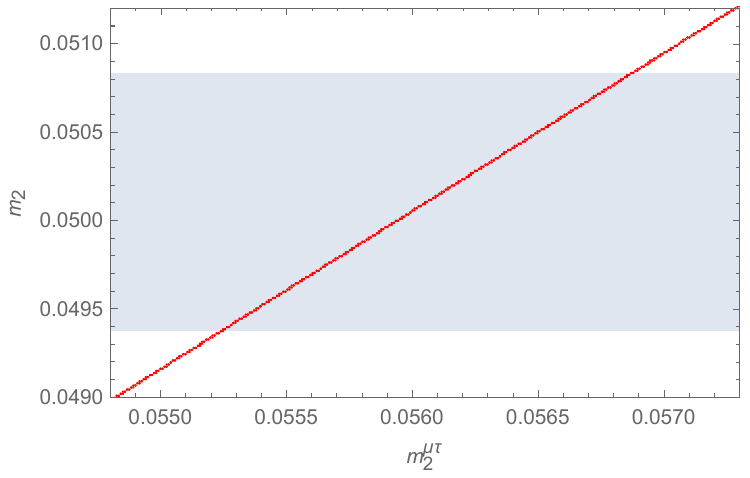}

\vspace{0.1cm}

\makebox[0.46\textwidth]{(a)}
\hspace{0.02\textwidth}
\makebox[0.46\textwidth]{(b)}

\vspace{0.3cm}

\includegraphics[width=0.46\textwidth]{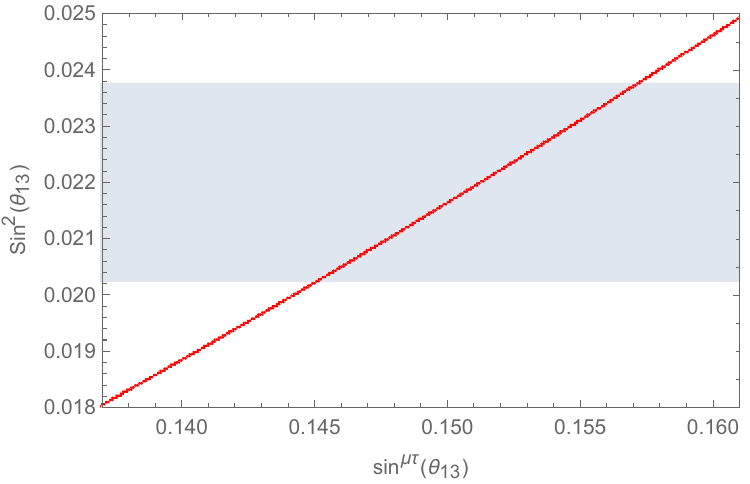}
\hspace{0.02\textwidth}
\includegraphics[width=0.46\textwidth]{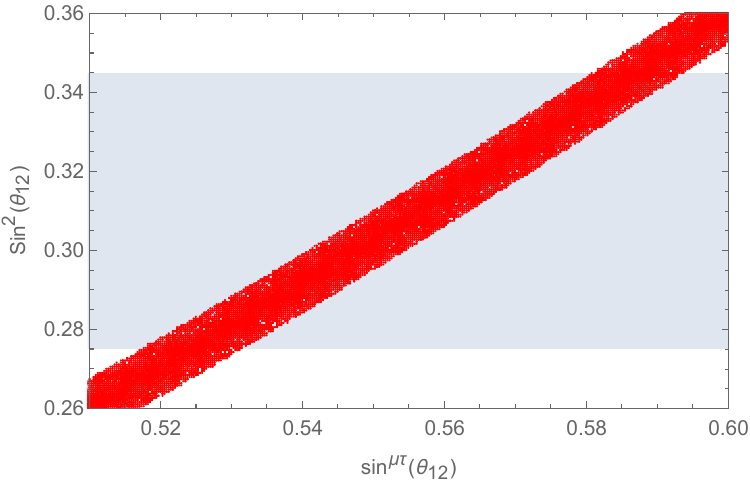}

\vspace{0.1cm}

\makebox[0.46\textwidth]{(c)}
\hspace{0.02\textwidth}
\makebox[0.46\textwidth]{(d)}

\caption{Correlation plots between (a) $m_1$ and $m_1^{\mu\tau}$ (b) $m_2$ and $m_2^{\mu\tau}$, (c) $\sin^2\theta_{13}$ and $\sin^2\theta_{13}^{\mu\tau}$ and (d) $\sin^2\theta_{12}$ and $\sin^2\theta_{12}^{\mu\tau}$ for $\tan\beta=50$ with $\Lambda_s=14\,\mathrm{TeV}$ for the case of IO. The horizontal blue band in each figure represents the $3\sigma$ allowed range of the concerned parameters.}
\end{figure}

\indent~ For $\tan\beta=30$ and $50$, the high-energy input set adopted for $\tan\beta=10$ does not provide phenomenologically consistent predictions even for $\Lambda_s=1~\mathrm{TeV}$ \cite{PD}. We therefore adopt the corresponding sets of input parameters that yield consistent low-energy predictions, as obtained in the previous analysis \cite{PD}. Using these input sets, we investigate the effect of increasing the SUSY-breaking scale to $\Lambda_s=7$ and $14~\mathrm{TeV}$. The corresponding low-energy results are presented in Tables~9 and 10 respectively. For both $\tan\beta=30$ and $50$, the predicted neutrino masses increase with increasing $\Lambda_s$, whereas the mass-squared differences progressively deviate from their experimentally allowed ranges at the higher SUSY-breaking scales. The mixing angles $\sin^2\theta_{12}$ and $\sin^2\theta_{13}$ also increase with $\Lambda_s$. In particular, for the higher values of $\Lambda_s$, $\sin^2\theta_{12}$ can move outside the allowed $3\sigma$ range. The atmospheric mixing angle remains close to the maximal value, with its low-energy prediction lying slightly below $0.5$, corresponding to the first octant. The CP phases, Jarlskog invariant, and effective Majorana mass exhibit a dependence on $\Lambda_s$ similar to that observed for $\tan\beta=10$.\\
\indent~These results indicate that the high-energy input mass eigenvalues must be readjusted at higher SUSY-breaking scales in order to maintain consistency with the low-energy neutrino oscillation data. Accordingly, for each combination of $\tan\beta$ and $\Lambda_s$, we select new values of $m_1^{\mu\tau}$ and $m_2^{\mu\tau}$ from the allowed high-energy parameter ranges, while keeping the remaining input parameters fixed. For $\tan\beta=10$ and $\Lambda_s=7~\mathrm{TeV}$, choosing $m_1^{\mu\tau}=0.049\ eV$ and $m_2^{\mu\tau}=0.0495\ eV$ yields the consistent values $\Delta m_{21}^2=7.01\ \times 10^{-5}\ eV^2$ and $\Delta m_{31}^2=2.52\ \times 10^{-3}\ eV^2$. The corresponding mixing angles are $\sin^2\theta_{12}=0.31842$, $\sin^2\theta_{23}=0.49991$, and $\sin^2\theta_{13}=0.02222$. The CP-phase predictions are $\delta=89.75^\circ$ and $\sigma^\prime=-0.000171^\circ$ for Case-I, while for Case-II we obtain $\delta=270.02^\circ$ and $\sigma^\prime=0.000171^\circ$. When $\Lambda_s$ is increased to $14~\mathrm{TeV}$, the same set of high-energy mass inputs does not yield consistent low-energy mass-squared differences. We therefore select a new set of high-energy mass eigenvalues, $m_1^{\mu\tau}=0.0485\ eV$ and $m_2^{\mu\tau}=0.049\ eV$. The resulting predictions are $\Delta m_{21}^2=8.03\ \times 10^{-5}\ eV^2$, $\Delta m_{31}^2=2.53\ \times 10^{-3}\ eV^2$, $\sin^2\theta_{12}=0.31964$, $\sin^2\theta_{23}=0.49989$, and $\sin^2\theta_{13}=0.02223$. The corresponding CP phases are $\delta=89.97^\circ$ and $\sigma^\prime=-0.0002^\circ$ for Case-I, whereas for Case-II we obtain $\delta=270.03^\circ$ and $\sigma^\prime=0.0002^\circ$. The same procedure is applied to $\tan\beta=30$ and $50$ at $\Lambda_s=7\ TeV$ and $14~\mathrm{TeV}$.  For $\tan\beta=30$, the selected high-energy mass eigenvalues are $m_1^{\mu\tau}=0.0489~\mathrm{eV}$ and $0.0480~\mathrm{eV}$, and $m_2^{\mu\tau}=0.0494~\mathrm{eV}$ and $0.0486~\mathrm{eV}$ for $\Lambda_s=7~\mathrm{TeV}$ and $14~\mathrm{TeV}$, respectively. The corresponding low-energy predictions are $\Delta m_{21}^2=7.90\times10^{-5}~\mathrm{eV}^2$ and $7.95\times10^{-5}~\mathrm{eV}^2$, $\Delta m_{31}^2=2.52\times10^{-3}~\mathrm{eV}^2$ and $2.56\times10^{-3}~\mathrm{eV}^2$, $\sin^2\theta_{12}=0.31558$ and $0.31559$, $\sin^2\theta_{23}=0.4999$ and $0.4998$, and $\sin^2\theta_{13}=0.02236$ and $0.02237$, respectively. For Case-I, we obtain $\delta=89.97^\circ$ and $89.98^\circ$, and $\sigma^\prime=-0.0001^\circ$ and $-0.0002^\circ$, whereas for Case-II, we obtain $\delta=270.02^\circ$ and $270.02^\circ$, and $\sigma^\prime=0.0001^\circ$ and $0.0002^\circ$, for $\Lambda_s=7~\mathrm{TeV}$ and $14~\mathrm{TeV}$, respectively. For $\tan\beta=50$, the selected high-energy mass eigenvalues are $m_1^{\mu\tau}=0.0487~\mathrm{eV}$ and $0.0494~\mathrm{eV}$, and $m_2^{\mu\tau}=0.0492~\mathrm{eV}$ and $0.0489~\mathrm{eV}$ for $\Lambda_s=7~\mathrm{TeV}$ and $14~\mathrm{TeV}$, respectively. The corresponding predictions are $\Delta m_{21}^2=7.42\times10^{-5}~\mathrm{eV}^2$ and $7.53\times10^{-5}~\mathrm{eV}^2$, $\Delta m_{31}^2=2.47\times10^{-3}~\mathrm{eV}^2$ and $2.42\times10^{-3}~\mathrm{eV}^2$, $\sin^2\theta_{12}=0.3244$ and $0.3267$, $\sin^2\theta_{23}=0.4999$ and $0.4998$, and $\sin^2\theta_{13}=0.02237$ and $0.02238$, respectively. For Case-I, the corresponding CP phases are $\delta=89.95^\circ$ and $89.94^\circ$, and $\sigma^\prime=-0.0001^\circ$ and $-0.0002^\circ$, while for Case-II we obtain $\delta=270.046^\circ$ and $270.055^\circ$, and $\sigma^\prime=0.0001^\circ$ and $0.0002^\circ$, for $\Lambda_s=7~\mathrm{TeV}$ and $14~\mathrm{TeV}$, respectively. These results show that phenomenologically viable low-energy predictions can be obtained at higher SUSY-breaking scales by appropriately adjusting the high-energy neutrino mass eigenvalues, while keeping the remaining high-energy input parameters fixed.
\clearpage
\begin{table}[t]
\centering
\begin{tabular}{lc cc}
\hline
 & & $\tan\beta=10$ \\
\hline
Parameter &$1\ \mathrm{TeV}$& $7\ \mathrm{TeV}$  & $14\ \mathrm{TeV}$  \\
 \hline
$m_1^{\mu\tau}$ & $0-0.057433$ &  $0$-$0.054588$
& $0$-$0.053787$\\
$m_2^{\mu\tau}$ &$0-0.056670$& $0$-$0.0546739$
& $0$-$0.052274$\\
$\sin\theta_{13}^{\mu\tau}$ & $0.142003-0.154365$& $0.14177$-$0.15468$
& $0.14177$-$0.15452$\\
$\sin\theta_{12}^{\mu\tau}$ & $0.523455-0.587091$ & $0.52236$-$0.58890$
& $0.52346$-$0.58855$\\
\hline
& & $\tan\beta=30$ \\
\hline
$m_1^{\mu\tau}$ & 0-0.057550 & $0$-$0.054548$
& $0$-$0.053770$ \\
$m_2^{\mu\tau}$ & 0-0.05680 & $0$-$0.05524$
& $0$-$0.054421$  \\
$\sin\theta_{13}^{\mu\tau}$ & $0.142683-0.155356$ & $0.14251$-$0.15536$
& $0.14259$-$0.15520$  \\
$\sin\theta_{12}^{\mu\tau}$ & $0.526360-0.588545$ & $0.52398$-$0.58944$
& $0.52160$-$0.58914$ \\
\hline
& & $\tan\beta=50$\\
\hline
$m_1^{\mu\tau}$  & $0-0.059418$ &$0$-$0.055639$
& $0$-$0.054668$ \\
$m_2^{\mu\tau}$  & $0-0.057033$ & $0$-$0.058001$
& $0$-$0.056908$\\
$\sin\theta_{13}^{\mu\tau}$  & $0.145247-0.157785$ & $0.14460$-$0.15767$
& $0.14453$-$0.15759$  \\
$\sin\theta_{12}^{\mu\tau}$  & $0.522727-0.589273$& $0.52220$-$0.58855$
& $0.52219$-$0.58825$ \\
\hline
\end{tabular}\caption{ Approximate allowed ranges of $m_i^{\mu\tau}$, $\sin\theta_{12}^{\mu\tau}$ and $\sin\theta_{13}^{\mu\tau}$ for $\tan\beta= 10,\ 30$ and $50$  with $\Lambda_s=  1\ TeV$, $7\ TeV$ and $14\ TeV$ for the case of IO.}
\end{table} 

\begin{table}[H]
\centering
\begin{tabular}{lcccc}
\hline
 & High-energy value & \multicolumn{3}{c}{Low-energy value at $\Lambda_{EW}$} \\
\cline{2-5}
\text{Parameter} & $10^{14}\,\mathrm{GeV}$
& $\Lambda_s=1\,\mathrm{TeV}$
& $\Lambda_s=7\,\mathrm{TeV}$
& $\Lambda_s=14\,\mathrm{TeV}$ \\
\hline
$m_3\,(\mathrm{eV})$ & 0 & 0 & 0 & 0 \\
$m_1\,(\mathrm{eV})$ & 0.054 & 0.050482 & 0.055372 & 0.056690 \\
$m_2\,(\mathrm{eV})$ & 0.055 & 0.051255 & 0.056426 & 0.057770 \\
$\sin^2\theta_{13}$ & 0.0222 & 0.02221 & 0.02222 & 0.02223 \\
$\sin^2\theta_{23}$ & 0.5 & 0.49999 &  0.49991  & 0.49989 \\
$\sin^2\theta_{12}$ & 0.3025 & 0.30811 & 0.31627 & 0.31716 \\
$\Delta m_{21}^2\,(10^{-5}\,\mathrm{eV}^2)$
& -- & 7.86 & 11.78 & 12.36 \\
$\Delta m_{31}^2\,(10^{-3}\,\mathrm{eV}^2)$
& -- & 2.54 & 3.066 & 3.214 \\
$\sum_i m_i\,(\mathrm{eV})$
& -- & 0.101737& 0.111798 & 0.114460 \\
\hline
\multicolumn{5}{c}{\text{Case-I}} \\
\hline
$\delta\,(^\circ)$ & 90
& 89.99
& 89.98
& 89.97 \\
$\sigma^\prime\,(^\circ)$ &0
& -0.000075
& -0.000171
& -0.00020 \\
$\phi_1(^\circ)$ & 90
& 89.99
& 89.98
& 89.97 \\
$J$ & -- & 0.032221 & 0.033623 & 0.033598 \\
$|\langle m\rangle_{ee}|\,(\mathrm{eV})$
& -- & 0.050510
& 0.054459
& 0.055755 \\
\hline
\multicolumn{5}{c}{\text{Case-II}} \\
\hline
$\delta\,(^\circ)$ & 270
& 270.0009
& 270.01
& 270.02 \\
$\sigma^\prime\,(^\circ)$ &0
& 0.000075
& 0.000171
& 0.00020 \\
$\phi_1\,(^\circ)$ & 270
& 270.009
& 270.01
& 270.02 \\
$J$ & -- & -0.032221 &- 0.033623 & -0.033598 \\
$|\langle m\rangle_{ee}|\,(\mathrm{eV})$
& -- & 0.050510
& 0.054459
& 0.055755 \\
\hline
\end{tabular}
\caption{High-energy input values at $\Lambda_{\mu\tau}=10^{14}\,\mathrm{GeV}$ and the corresponding low-energy values at $\Lambda_{EW}$ for $\tan\beta=10$ and $\Lambda_s=1\ TeV$, $7\ TeV$ and $14~\mathrm{TeV}$in the IO scenario.}
\label{tab:IO_1tev_con}
\end{table}

\begin{table}[H]
\centering
\begin{tabular}{lcccc}
\hline
 & High-energy value & \multicolumn{3}{c}{Low-energy value at $\Lambda_{EW}$} \\
\cline{2-5}
\text{Parameter} & $10^{14}\,\mathrm{GeV}$
& $\Lambda_s=1\,\mathrm{TeV}$
& $\Lambda_s=7\,\mathrm{TeV}$
& $\Lambda_s=14\,\mathrm{TeV}$ \\
\hline
$m_3\,(\mathrm{eV})$ & 0 & 0 & 0 & 0 \\
$m_1\,(\mathrm{eV})$ & 0.0558 & 0.049900 & 0.057199 & 0.058568 \\
$m_2\,(\mathrm{eV})$ & 0.0561 & 0.050600 & 0.057564 & 0.058947 \\
$\sin^2\theta_{13}$ & 0.0222 & 0.02226 & 0.02239 & 0.02240 \\
$\sin^2\theta_{23}$ & 0.5 & 0.49999 &  0.49925  & 0.49910 \\
$\sin^2\theta_{12}$ & 0.3025 & 0.32501 & 0.34406 & 0.36978 \\
$\Delta m_{21}^2\,(10^{-5}\,\mathrm{eV}^2)$
& -- & 7.03 & 4.19 & 4.45 \\
$\Delta m_{31}^2\,(10^{-3}\,\mathrm{eV}^2)$
& -- & 2.49 & 3.272 & 3.430 \\
$\sum_i m_i\,(\mathrm{eV})$
& -- & 0.1005& 0.114763 & 0.117515 \\
\hline
\multicolumn{5}{c}{\text{Case-I}} \\
\hline
$\delta\,(^\circ)$ & 90
& 89.83
& 89.37
& 89.29 \\
$\sigma^\prime\,(^\circ)$ &0
& -0.000073
& -0.00152
& -0.00181 \\
$\phi_1(^\circ)$ & 90
& 89.83
& 89.37
& 89.29  \\
$J$ & -- & 0.033824 & 0.033962 & 0.033423 \\
$|\langle m\rangle_{ee}|\,(\mathrm{eV})$
& -- & 0.050520
& 0.055994
& 0.057329 \\
\hline
\multicolumn{5}{c}{\text{Case-II}} \\
\hline
$\delta\,(^\circ)$ & 270
& 270.083
& 270.51
& 270.62 \\
$\sigma^\prime\,(^\circ)$ &0
& 0.000073
& 0.00152
& 0.00181 \\
$\phi_1\,(^\circ)$ & 270
& 270.083
& 270.01
& 270.02 \\
$J$ & -- & 0.033824 & 0.033962 & 0.033423 \\ \\
$|\langle m\rangle_{ee}|\,(\mathrm{eV})$
& -- & 0.050520
& 0.055994
& 0.057329 \\
\hline
\end{tabular}
\caption{High-energy input values at $\Lambda_{\mu\tau}=10^{14}\,\mathrm{GeV}$ and the corresponding low-energy values at $\Lambda_{EW}$ for $\tan\beta=30$ and $\Lambda_s=1\ TeV$, $7\ TeV$ and $14~\mathrm{TeV}$ in the IO scenario.}
\label{tab:IO_30tev_con}
\end{table}

\begin{table}[H]
\centering
\begin{tabular}{lcccc}
\hline
 & High-energy value & \multicolumn{3}{c}{Low-energy value at $\Lambda_{EW}$} \\
\cline{2-5}
\text{Parameter} & $10^{14}\,\mathrm{GeV}$
& $\Lambda_s=1\,\mathrm{TeV}$
& $\Lambda_s=7\,\mathrm{TeV}$
& $\Lambda_s=14\,\mathrm{TeV}$ \\
\hline
$m_3\,(\mathrm{eV})$ & 0 & 0 & 0 & 0 \\
$m_1\,(\mathrm{eV})$ & 0.0576 & 0.050400 & 0.059097 & 0.060523 \\
$m_2\,(\mathrm{eV})$ & 0.0580 & 0.050110 & 0.059624 & 0.061081 \\
$\sin^2\theta_{13}$ & 0.0222 & 0.02227 & 0.02246 & 0.02247 \\
$\sin^2\theta_{23}$ & 0.5 & 0.49998 &  0.49792  & 0.49751 \\
$\sin^2\theta_{12}$ & 0.3025 & 0.34322 & 0.59918 & 0.65528 \\
$\Delta m_{21}^2\,(10^{-5}\,\mathrm{eV}^2)$
& -- & 7.11 & 6.26 & 6.78 \\
$\Delta m_{31}^2\,(10^{-3}\,\mathrm{eV}^2)$
& -- & 2.54 & 3.35 & 3.67 \\
$\sum_i m_i\,(\mathrm{eV})$
& -- & 0.1015& 0.118721 & 0.121604 \\
\hline
\multicolumn{5}{c}{\text{Case-I}} \\
\hline
$\delta\,(^\circ)$ & 90
& 89.92
& 88.87
& 88.64 \\
$\sigma^\prime\,(^\circ)$ &0
& -0.0008
& -0.004205
& -0.005029\\
$\phi_1(^\circ)$ & 90
& 89.92
& 88.87
& 88.64   \\
$J$ & -- & 0.031520 & 0.025719 & 0.024119 \\
$|\langle m\rangle_{ee}|\,(\mathrm{eV})$
& -- & 0.051480
& 0.057830
& 0.059209 \\
\hline
\multicolumn{5}{c}{\text{Case-II}} \\
\hline
$\delta\,(^\circ)$ & 270
& 270.156
& 270.133
& 270.36\\
$\sigma^\prime\,(^\circ)$ &0
& 0.00074
& 0.004205
& 0.005029 \\
$\phi_1\,(^\circ)$ & 270
& 270.156
& 270.133
& 270.36 \\
$J$ & -- & 0.031520 & 0.025719 & 0.024119 \\
$|\langle m\rangle_{ee}|\,(\mathrm{eV})$
& -- & 0.051480
& 0.057830
& 0.059209 \\
\hline
\end{tabular}
\caption{High-energy input values at $\Lambda_{\mu\tau}=10^{14}\,\mathrm{GeV}$ and the corresponding low-energy values at $\Lambda_{EW}$ for $\tan\beta=50$ and $\Lambda_s=1\ TeV$, $7\ TeV$, and $14~\mathrm{TeV}$ in the IO scenario.}
\label{tab:IO_50tev_con}
\end{table}
\section{Summary and discussion}
\indent~The $\mu$--$\tau$ reflection symmetry provides an appealing framework for describing the observed pattern of lepton mixing, predicting $\theta_{23}=45^\circ$ and $\delta=90^\circ$ or $270^\circ$. Since radiative corrections can break a flavor symmetry imposed at a high-energy scale, their study provides a connection between high-energy flavor structure and low-energy neutrino phenomenology. In our previous work \cite{PD}, we investigated radiative deviations from $\mu$--$\tau$ reflection symmetry in the minimal seesaw framework. The high-energy and low-energy parameters are connected through analytical expressions derived from the one-loop RGE of the effective Majorana neutrino mass matrix using the integral solution method. The RGE evolution is governed by the MSSM above $\Lambda_s$ and by the SM below it. We investigate the effects of varying the SUSY-breaking scale, considering three representative values, $\Lambda_s=1\ TeV$, $7\ TeV$, and $14\ TeV$, for three different values of $\tan\beta=10$, $30$, and $50$.\\
\indent~ For NO, increasing $\Lambda_s$ enhances the accumulated radiative corrections, leading to a systematic increase in the low-energy neutrino masses and corresponding shifts in the mass-squared differences. For fixed high-energy mass inputs, the mass-squared differences consequently move outside their experimentally allowed $3\sigma$ ranges at larger $\Lambda_s$, whereas the mixing angles exhibit comparatively mild variations. In particular, $\sin^2\theta_{23}$ remains close to its symmetry value of $0.5$, with a small shift towards the second octant. The CP phases likewise remain close to their symmetry values, with their deviations showing a mild dependence on $\Lambda_s$. The Jarlskog invariant and the effective Majorana mass also acquire small radiative corrections.
We further find that high-energy mass inputs compatible with low-energy data at $\Lambda_s=1~\mathrm{TeV}$ do not generally remain viable when $\Lambda_s$ is increased. This sensitivity is particularly evident in the mass-squared differences. By readjusting the high-energy neutrino mass eigenvalues within their allowed ranges, while keeping the other high-energy inputs fixed, phenomenologically consistent low-energy predictions can be recovered at $\Lambda_s=7\ TeV$ and $14~\mathrm{TeV}$. Thus, the effects induced by a higher SUSY-breaking scale can be accommodated through corresponding changes in the high-energy neutrino masses.\\
\indent~The IO case exhibits a qualitatively similar dependence on $\Lambda_s$. The low-energy neutrino masses increase with the SUSY-breaking scale, while the mass-squared differences become increasingly sensitive to the accumulated radiative corrections. The solar and reactor mixing angles show a systematic but relatively small dependence on $\Lambda_s$, whereas $\sin^2\theta_{23}$ remains close to $0.5$. In contrast to NO, its radiative shift is towards the first octant. The Dirac CP phase also shows a dependence on the symmetry case, with opposite trends for the two choices $\delta^{\mu\tau}=90^\circ$ and $270^\circ$. The magnitude of the radiative deviations increases further with $\tan\beta$; for $\tan\beta=30$ and $50$, fixed high-energy inputs can lead to mass-squared differences and $\sin^2\theta_{12}$ outside their allowed ranges at larger $\Lambda_s$. As in the NO case, consistency with low-energy oscillation data can be restored by appropriately readjusting the high-energy neutrino mass eigenvalues. Overall, our results demonstrate that the SUSY-breaking scale is an important parameter governing radiative deviations from $\mu$--$\tau$ reflection symmetry in the minimal seesaw framework.

\end{document}